\documentclass[12pt,a4paper]{article}
\usepackage{amsmath, caption, longtable, paralist, amsfonts, amssymb, setspace}
\usepackage[top=1.5in, bottom=1.5in, left=1.1in, right=1.1in]{geometry}
\DeclareCaptionStyle{italic}[justification=centering]{labelfont={bf}, textfont={it}, labelsep=colon}
\usepackage{psfrag, epsf}
\usepackage[dvipsnames]{xcolor}
\usepackage{enumerate}
\usepackage{url} 
\usepackage{caption}
\usepackage{subcaption}
\usepackage{bbm, dsfont, mathpazo, bm}
\usepackage{comment}
\usepackage{amsthm}
\usepackage{float}
\usepackage{enumitem}
\usepackage{booktabs, microtype, rotating} 
\usepackage{xr-hyper}
\usepackage[pdftex,colorlinks=true]{hyperref}
\definecolor{darkblue}{rgb}{0,0,.6}
\hypersetup{citecolor=darkblue,linkcolor=darkblue,urlcolor=darkblue}

\newcommand{\blind}{0}

\newtheorem{theorem}{Theorem}
\newtheorem{proposition}{Proposition}

\usepackage{xcolor,colortbl}

\definecolor{Gray}{gray}{0.85}
\definecolor{LightCyan}{rgb}{0.88,1,1}

\newcolumntype{a}{>{\columncolor{Gray}}c}
\newcolumntype{b}{>{\columncolor{white}}c}

\usepackage{mathtools}
\usepackage{graphicx}
\usepackage{multirow}

\usepackage{algpascal}
\usepackage{amsmath, amssymb, amsthm}
\usepackage{textcomp}
\usepackage[export]{adjustbox}

\usepackage{tikz}

\usepackage{smartdiagram}
\usepackage[utf8]{inputenc}
\usetikzlibrary{arrows,positioning}
\usepackage{makecell} 
\setcellgapes{5pt}

\DeclareMathOperator*{\argmin}{arg\,min}

\graphicspath{{plots/}}

\newsavebox\CBox

\usepackage{orcidlink}
\date{}
\AtBeginDocument{}
\usepackage{cleveref}
\usepackage{algorithm}
\usepackage{algpseudocode}
\usepackage{natbib}
\usepackage{notoccite}
\begin{document}
	
	\def\spacingset#1{\renewcommand{\baselinestretch}{#1}\small\normalsize} \spacingset{1}
	
	\if0\blind
	{
		\title{\bf Nonlinear tests of independence for circular time series}
		\author{\'{A}ngel L\'{o}pez-Oriona\orcidlink{0000-0003-1456-7342}\thanks{Postal address: Department of Mathematics and Statistics, Zayed University, P.O. Box 19282, Dubai, United Arab Emirates. E-mail: lopezoriona@outlook.com}  \hspace{.2cm}\\  
			Department of Mathematics and Statistics\\ 
			Zayed University\\ Dubai, United Arab Emirates \\ 
			\\
			José A. Vilar\orcidlink{0000-0001-5494-171X} \\
			Department of Mathematics \\
			University of A Coruña \\A Coruña, Spain
		}
		\maketitle
	} \fi
	
	\if1\blind
	{
		\title{\bf Nonlinear tests of independence for circular time series}
	} \fi
	
	\bigskip
   \begin{abstract}
We propose new tests of serial independence for circular time series based on the circular quantile autocorrelation. Defined as the correlation between indicators of membership in quantile-centered circular arcs for observations separated by a given lag, the circular quantile autocorrelation captures complex dependence structures that conventional second-order circular correlation measures may miss. Building on this framework, we introduce omnibus test statistics that aggregate dependence information across quantile levels and arc radii. We derive their limiting null distributions and establish consistency under mild regularity conditions. Extensive simulation experiments assess finite-sample size and power, showing that the proposed procedure reliably detects complex forms of serial dependence and compares favorably with existing competitors across a range of scenarios. Applications to wind direction time series from the Italian Alps and British Columbia illustrate the practical utility of the methodology. The test also gives rise to intuitive graphical tools for visualizing and interpreting serial dependence across lags and directional regions. The resulting framework provides a flexible and interpretable approach to detecting serial dependence that respects the geometry of circular data.
		\vspace{.1in}
		
		
	\end{abstract}	
	
	\doublespacing
	
   \section{Introduction}\label{sectionintroduction}
	
   Directional statistics is a branch of statistics concerned with observations that represent directions or orientations. In many applications, these observations take values on the unit circle (e.g., wind directions, times of day, or animal movement bearings), giving rise to the field of circular statistics. Unlike classical statistical methods, which treat observations as points in Euclidean space, circular statistics explicitly accounts for the periodic geometry of the circle, where values separated by multiples of $2\pi$ represent the same direction. This perspective enables more appropriate inference, modeling, and forecasting in settings where cyclic structure plays a fundamental role. Applications arise in a wide range of disciplines, including meteorology, ecology, chronobiology, and environmental sciences. For comprehensive introductions to directional and circular statistics, see \citet{fisher1995}, \citet{mardia2000directional}, \citet{jammalamadaka2001topics}, \citet{pewsey2013circular}, and \citet{pewsey2021recent}.
          
   In many applications, circular measurements are collected sequentially, giving rise to circular time series. The main goal in this setting is to characterize, understand, and model the temporal dependence structure of angular observations. Notable examples include meteorological applications, where wind direction is recorded at hourly or daily intervals and the resulting series of angles is used to study prevailing patterns, persistence, and regime changes; chronobiological studies, where the timing of physiological or behavioural phases (such as onset of sleep, hormone secretion peaks, or locomotor activity) is represented as a phase angle on the circadian cycle and tracked across successive days; and recurrent event data, where the times of events within a fixed period (for instance, within a 24-hour day or over an annual cycle) are mapped onto the circle to analyse temporal clustering or periodicity across days or years. Statistical methodology for circular time series has advanced to address the unique challenges of both circular geometry and temporal dependence; established developments and applications may be found in \cite{fisher1994time}, \cite{holzmann2006hidden}, \cite{breckling2012analysis}, and \cite{harvey2024modelling}.
   
   A classical problem in time series analysis is to assess whether the observations exhibit serial dependence \citep{box2015time}. This diagnostic is crucial for understanding the dynamic properties of the process, for guiding model specification and assessment, and for performing subsequent tasks such as forecasting and inference. In the real-valued setting, standard tools such as sample autocorrelations and correlograms provide an initial, interpretable summary of the dependence structure across lags, and they underpin many model-building strategies (e.g., ARMA identification) as well as residual diagnostics. When dealing with circular time series, however, the situation is more delicate. Circular observations take values on the unit circle and exhibit features such as periodicity and the absence of a natural origin, so classical tools that treat the data as real-valued, like the usual autocorrelation function, may be misleading or even meaningless. As a result, specialized methodologies are needed to assess whether a time series of circular observations exhibits serial dependence at given lags, and such methods should respect the geometry of the circle while retaining an interpretable link to familiar time series concepts.

   Although tests for serial independence in the context of circular time series are not common in the literature, there exist many contributions on testing independence (or uncorrelatedness) between two circular random variables, which could be naturally extended to a temporal setting. In this context, classical measures of circular correlation have been proposed by \citet{jupp1980general}, \citet{fisher1983correlation}, \citet{jammalamadaka1988correlation}, and \citet{shieh1994testing}. In an alternative spirit, \citet{rothman1971tests} introduced a Cramér–von Mises–type test of independence. In parametric contexts related to well-known models for circular data, likelihood-based tests can also be employed; see, for example, \citet{mardia1978spherical} and \citet{shieh2005inferences}. More recently, \citet{zhan2019circular} introduced a moment correlation coefficient to measure T-linear association between circular measurements on the torus, as well as a rank correlation coefficient based on an order function; specific versions of both coefficients are provided for the case where the observations form a circular time series. Furthermore, \citet{garcia2024nonparametric} proposed nonparametric tests of independence based on trigonometric moments. In particular, they developed tests that are locally and asymptotically optimal against bivariate cosine von Mises alternatives, as well as omnibus procedures that are consistent against a broader class of alternatives, including a circular analogue of the landmark distance covariance test of \citet{szekely2007}.

   Many of the procedures mentioned above are either focused on measuring linear association or restricted to particular types of circular distributions. A general measure of dependence addressing these issues, the circular quantile autocorrelation (CQA), was proposed by \citet{lopez2025fuzzy} in the context of fuzzy clustering of circular time series of wind direction, where it showed a strong ability to discriminate between the generating processes of the time series. CQA is based on measuring the correlation between the indicator of membership in certain circular arcs (centered at circular quantiles) of the circular variable at time $t$ and the corresponding lagged variable at time $t+l$, for a given lag $l$. By construction, this quantity can capture a broad range of dependence patterns in the time series. The main goal of this work is to go beyond the purely computational use of CQA by establishing its asymptotic properties and exploiting them in a formal testing framework. In this way, we put forward CQA as the key building block for test statistics designed to detect serial dependence in circular time series.

  In a nutshell, this work revolves around using CQA for testing
\[
H_0:\ \{\Theta_t,\ t\in\mathbb{Z}\}\ \text{is an i.i.d.\ sequence of random variables on the unit circle},
\]
based on a realization of the circular stochastic process $\{\Theta_t,t\in\mathbb{Z}\}$, against broad classes of alternatives characterized by serial dependence. In this context, the main contributions can be summarized as follows. First, CQA is formally defined for strictly stationary circular stochastic processes within a hypothesis testing framework, and its fundamental statistical properties are examined. Second, building on this construction, CQA-based test statistics are introduced for detecting serial dependence in circular time series, with particular emphasis on an omnibus statistic that, for a fixed lag, aggregates CQA values over a grid of probability levels and radii of the arcs. Third, the asymptotic distribution of these statistics under the null hypothesis of serial independence is derived, and the resulting tests are shown to be consistent under standard stationarity and ergodicity conditions. Fourth, the finite-sample behavior of the omnibus procedure is investigated through an extensive simulation study, its performance is compared with that of competing methods, and its practical relevance is illustrated through applications to real-world circular time series of wind direction from the Italian Alps and British Columbia. Finally, we introduce a graphical tool that complements formal testing by displaying serial dependence across lags and helping identify the directional regions involved.

   The rest of this paper is organized as follows. Section~\ref{sectionbackground} provides the essential background and introduces the formal definitions of CQA and the associated omnibus test statistic. The asymptotic behavior of the natural estimator of CQA and the omnibus statistic is investigated in Section~\ref{sectionasymptotics}. Section~\ref{sectiontesting} then details the construction of a new serial dependence test based on the omnibus statistic. Section~\ref{sectionsimulations} reports the results of extensive simulation experiments assessing the finite-sample behavior of the omnibus test, while Section~\ref{sectionrealdata} demonstrates its use with real data applications involving time series of wind direction. Concluding remarks, implications of the findings, and opportunities for future research are discussed in Section~\ref{sectiondiscussion}. Proofs of the theoretical results are provided in the Supplement, together with additional details on the computation of the null distribution of the proposed omnibus test statistic.
 
   \section{Circular quantile autocorrelation}\label{sectionbackground}
   
   Following \citet{lopez2025fuzzy}, we introduce the concepts of circular quantile autocovariance and CQA, and subsequently define an omnibus test statistic based on an estimator of the latter. We also discuss the notion of circular quantile adopted throughout this paper.

   \subsection{Circular quantile autocorrelation and test statistics}\label{subsectioncqats}

Let $\{\Theta_t, t \in \mathbb{Z}\}$ be a strictly stationary stochastic process of circular random variables, measured as angles with respect to a common zero (reference) direction and in the counterclockwise orientation, with range identified with the interval $[0, 2\pi)$. For $p \in (0,1)$, denote by $q_p \in (0, 2\pi]$ the circular quantile (see Section \ref{subsectioncq}) of level $p$ of the process $\{\Theta_t,t\in\mathbb{Z}\}$. To describe local behavior around a given quantile, consider, for $p \in (0,1)$ and $w \in (0,\pi)$, the arc $A_{p,w}$ on the unit circle with center $q_p$ and radius $w$. Writing
   	\[
   	A_{p,w}^* \;=\; \big\{\Psi \in [0,2\pi) : \Psi_1(p,w) \leq \Psi \leq \Psi_2(p,w)\big\},
   	\]
   	with
   	\begin{align*}
   		\Psi_1(p,w) &= \min\big\{(q_p - w) \bmod (2\pi),\, (q_p + w) \bmod (2\pi)\big\},\\
   		\Psi_2(p,w) &= \max\big\{(q_p - w) \bmod (2\pi),\, (q_p + w) \bmod (2\pi)\big\},
   	\end{align*}
   	we define
   	\begin{equation*}
   		A_{p,w} \;=\;
   		\begin{cases}
   			A_{p,w}^*, & \text{if } (q_p - w) \ge 0 \text{ and } (q_p + w) < 2\pi,\\[0.2cm]
   			\overline{A_{p,w}^*}, & \text{otherwise},
   		\end{cases}
   	\end{equation*}
   	where $\overline{(\cdot)}$ denotes the complement on the unit circle. 
   	The set $A_{p,w}$ can be interpreted as the neighborhood of the $p$th circular quantile with angular radius $w$, and thus encodes whether an observation lies close to $q_p$ along the circle. 
   	
   	For a fixed lag $l \in \mathbb{Z}$ and a pair of probability levels $(\tau,\tau') \in (0,1)^2$, define the \textit{circular quantile autocovariance} as the covariance between the indicator functions of membership in the corresponding arcs at times $t$ and $t+l$:
   	\begin{equation}\label{cqacov}
   		\begin{split}
   			\gamma(\tau,\tau',l,r)
   			&= \operatorname{Cov}\Big(I\{\Theta_t \in A_{\tau,r}\},\, I\{\Theta_{t+l} \in A_{\tau',r}\}\Big)\\
   			&= P\big(\Theta_t \in A_{\tau,r},\, \Theta_{t+l} \in A_{\tau',r}\big)
   			- P\big(\Theta_t \in A_{\tau,r}\big)\,P\big(\Theta_{t+l} \in A_{\tau',r}\big),
   		\end{split}
   	\end{equation}
   	where $r \in (0,\pi)$ denotes the chosen radius and $I\{\cdot\}$ denotes the standard binary indicator function. This quantity extends the classical quantile autocovariance to the circular setting by focusing on joint occurrences of the process in neighborhoods of specified circular quantiles at different time points. 
   	
   	Assuming that the probabilities $P\big(\Theta_t \in A_{\tau,r}\big)$ and $P\big(\Theta_{t+l} \in A_{\tau',r}\big)$ are strictly between 0 and 1, normalizing Equation \eqref{cqacov} yields the \textit{circular quantile autocorrelation} (CQA) of lag $l$ and radius $r$ for levels $(\tau,\tau')$:
   	\begin{equation}\label{eq:cqa_def}
   		\begin{split}
   			\rho(\tau,\tau',l,r)
   			&= \frac{\gamma(\tau,\tau',l,r)}{\Big[P(\Theta_t \in A_{\tau,r})\,P(\Theta_{t+l} \in A_{\tau',r})\,\big(1 - P(\Theta_t \in A_{\tau,r})\big)\,\big(1 - P(\Theta_{t+l} \in A_{\tau',r})\big)\Big]^{1/2}}.
   		\end{split}
   	\end{equation}
   	By construction, $\rho(\tau,\tau',l,r) \in [-1,1]$ and $\rho(\tau,\tau',l,r) = \rho(\tau',\tau,-l,r)$, so CQA serves as a bounded measure of lagged dependence on the circle that is sensitive to distributional features beyond second-order moments.
   	
   	In applications, $\gamma(\tau,\tau',l,r)$ and $\rho(\tau,\tau',l,r)$ are estimated from a $T$-length realization of the circular process, $\boldsymbol{\Theta}_T = (\theta_1,\theta_2,\ldots,\theta_T)$, often referred to as a \textit{circular time series}.
   	Let $\widehat{q}_p$ denote an estimator of the circular $p$th quantile, and let $\widehat{A}_{p,w}$ be the arc with center $\widehat{q}_p$ and radius $w$. 
   	Natural estimators of the marginal and joint probabilities appearing in Equation \eqref{cqacov} are then given by
   	\begin{align}
   		\widehat{P}(\Theta_t \in A_{p,w})
   		&= \frac{1}{T} \sum_{i=1}^T I\{\theta_i \in \widehat{A}_{p,w}\},\label{eq:phat_marg}\\
   		\widehat{P}(\Theta_t \in A_{p,w},\, \Theta_{t+l} \in A_{p',w})
   		&= \frac{1}{T} \sum_{i=1}^{T-l} I\{\theta_i \in \widehat{A}_{p,w}\}\,I\{\theta_{i+l} \in \widehat{A}_{p',w}\},\label{eq:phat_joint}
   	\end{align}
   	for $p,p' \in (0,1)$. Substituting Equation \eqref{eq:phat_marg} and \eqref{eq:phat_joint} into Equation \eqref{cqacov} and Equation \eqref{eq:cqa_def} yields the empirical circular quantile autocovariance, $\widehat{\gamma}(\tau,\tau',l,r)$, and autocorrelation, $\widehat{\rho}(\tau,\tau',l,r)$. The latter forms the basic building block of the testing procedures developed in this manuscript.

The estimator $\widehat{\rho}(\tau, \tau', l, r)$ can be used as a test statistic for detecting serial dependence in a circular time series at a given lag $l \in \mathbb{Z}$, for fixed probability levels $(\tau, \tau') \in (0,1)^2$ and radius $r \in (0,\pi)$. To capture information on dependence across a range of angular scales, we first consider, for fixed $(\tau,\tau',l)$, the supremum-type statistic
\begin{equation}\label{ss}
  S_T(\tau,\tau',l)
  \;=\;
  \sup_{r \in (0,\pi)} \big|\widehat{\rho}(\tau,\tau',l,r)\big|.
\end{equation}
This quantity summarizes, for a given pair of quantile levels, the strongest absolute CQA over all neighborhood sizes $r$, thereby allowing the procedure to adapt to the most informative angular scale of dependence.

To aggregate information on serial dependence across different parts of the circular marginal distribution, we then construct an omnibus statistic by integrating $S_T(\tau,\tau',l)$ over pairs of quantile levels:
\begin{equation}\label{so}
  W_T(l)
  \;=\;
  \int_0^1 \int_0^1
  S_T(\tau,\tau',l)\,d\tau\,d\tau'
  \;=\;
  \int_0^1 \int_0^1
  \sup_{r \in (0,\pi)} \big|\widehat{\rho}(\tau,\tau',l,r)\big|
  \,d\tau\,d\tau'.
\end{equation}
The statistic $W_T(l)$ thus combines scale-adapted CQA over $(0,\pi)$ with an averaging over $(\tau,\tau') \in (0,1)^2$, yielding an omnibus measure of serial dependence at lag $l$ that is sensitive to a broad range of quantile combinations while remaining adaptive to the underlying angular scale of dependence.

   \subsection{Circular quantiles}\label{subsectioncq}

   Throughout this paper, we employ the notion of spherical quantile proposed by \citet{ley2014new}, which we briefly introduce here for the circular case. Let $\boldsymbol{\mu}_\text{m}$ denote the unique median direction of the process $\{\Theta_t, t \in \mathbb{Z}\}$, viewed as a unit vector on the unit circle; it is related to its angular counterpart $\phi_\text{m}\in[0,2\pi)$ through $\boldsymbol{\mu}_\text{m}=(\cos{\phi_\text{m}}, \sin{\phi_\text{m}})'$. Although several notions of median on the unit sphere based on different depth concepts exist~\citep{liu1992ordering}, hereafter we assume that $\boldsymbol{\mu}_\text{m}$ is the well-known spherical median~\citep{fisher1985spherical}. That is, $\phi_\text{m}$ is given by 
\[
\phi_\text{m} = \argmin_{\alpha \in [0, 2\pi)} \mathbb{E}\big[d_\text{GC}(\Theta_1, \alpha)\big],
\]
where $d_\text{GC}(\cdot, \cdot)$ denotes the great circle distance, that is, $d_\text{GC}(\beta, \delta)=\min\{\,|\beta - \delta|,\; 2\pi - |\beta - \delta|\,\}
$ for $\beta, \delta \in [0, 2\pi)$. Let $\psi_\tau(u) = u\bigl(\tau - I\{u < 0\}\bigr)$, $u \in \mathbb{R}$, $\tau \in (0,1)$, denote the quantile check function \citep{koenker2005quantile}. Then, for $\tau \in (0,1)$, the so-called projection quantile of level $\tau$ \citep{ley2014new} is defined as
\[
   c_\tau = \argmin_{c \in [-1,1]} \, \mathbb{E}\big[ \psi_\tau(\boldsymbol{X}_1' \boldsymbol{\mu}_\text{m} - c) \big],
\]
where $\{\boldsymbol{X}_t=(\cos{\Theta_t}, \sin{\Theta_t})', t \in \mathbb{Z}\}$ is the unit vector representation of $\{\Theta_t, t \in \mathbb{Z}\}$. Note that $c_\tau$ is the univariate quantile obtained by projecting the random vector $\boldsymbol{X}_1$ onto the median direction $\boldsymbol{\mu}_\text{m}$, hence the name projection quantile.

The above quantile concept is clearly one for directional data, since the median direction $\boldsymbol{\mu}_\text{m}$, along which the data are ordered, is fixed from the outset. Note, however, that $c_\tau$ is not defined on the unit circle but on the interval $[-1,1]$, and therefore, $c_\tau$ cannot be used as a center for the arcs considered in the definition of CQA. To address this, we consider the two directions on the unit circle that correspond to $c_\tau$, that is, we define $q_{\tau}^+, q_{\tau}^- \in [0, 2\pi)$ as
\[
q_{\tau}^+ = \bigl(\phi_\text{m} + \arccos(c_\tau)\bigr) \bmod 2\pi,
\qquad
q_{\tau}^- = \bigl(\phi_\text{m} - \arccos(c_\tau)\bigr) \bmod 2\pi,
\]
which are the two directions whose projections onto the median direction equal $c_\tau$. They are equidistant from the median and lie on opposite sides of it. 

A unique circular quantile $q_\tau$ could be defined by selecting one of the two directions $q_{\tau}^+$ or $q_{\tau}^-$ according to some criterion. For instance, one could choose the direction that is closest to a reference direction of interest $\phi_0$, or the one that lies in a specified circular region of interest. Another possibility is to work with both arc centers ($q_{\tau}^+$ and $q_{\tau}^-$) for each value of $\tau \in (0,1)$ within our CQA framework, which is the approach adopted in this paper (see Section~\ref{subsectionimplementation}). It is worth noting that, in this case, the theoretical results used for testing (see Section~\ref{sectionasymptotics}), concerning the discretized version of the statistic $W_T(l)$, remain valid as in the setting where $q_\tau$ is uniquely determined, as discussed in the proofs in the Supplement.

We recall here the elegant concept of quantiles proposed by \citet{konen2023spatial} for data on the hypersphere $\mathcal{S}^{d-1} = \{\boldsymbol{x} \in \mathbb{R}^d : \|\boldsymbol{x}\| = 1\}$, which naturally applies to circular data. This notion takes the Fréchet median as a reference point on the sphere and defines quantiles as points on the sphere indexed by a scalar order $\alpha \in (0,1)$ and a direction given by a unit vector in the tangent space to $\mathcal{S}^{d-1}$ at the Fréchet median. In the circular case, once the Fréchet median is fixed, there are only two possible directions of movement, so, for any $\alpha \in (0,1)$, there are two quantiles at level $\alpha$, similarly to the considered $q_{\tau}^+$ and $q_{\tau}^-$. These quantiles are directly associated with the standard quantiles of a real-valued random variable defined on a suitably chosen interval of length $2\pi$, appropriately parametrized in both the clockwise and counterclockwise orientations. Although the quantile notion of \citet{konen2023spatial} is, in general, more flexible than that of \citet{ley2014new}, in the simple circular framework considered in this manuscript, where quantiles are used as reference points to construct CQA and the associated test statistics, we employ the quantile concept of \citet{ley2014new} for simplicity.

The following proposition establishes that CQA is invariant to the choice of the reference direction (a property known as rotation-invariance) under a specific choice of circular quantile.

\begin{proposition}\label{prop1}
Let $\{\Theta_t, t \in \mathbb{Z}\}$ be a strictly stationary circular stochastic process admitting a unique median direction. For $p \in (0,1)$, set the circular quantile $q_p$ used in the definition of CQA as $q_p = q_{p}^+$ (or analogously as $q_p = q_{p}^-$). Then, for any $\tau,\tau' \in (0,1)$ and $r \in (0,\pi)$, the quantity $\rho(\tau,\tau',l,r)$ is invariant under the choice of the reference direction. Moreover, if $q_{p}^+$ (or $q_{p}^-$) is estimated from the natural estimators of $\phi_\text{m}$ and $c_p$ introduced in \citet{ley2014new}, then the estimator $\widehat{\rho}(\tau,\tau',l,r)$ is also invariant under the choice of the reference direction. 
\end{proposition}

According to Proposition \ref{prop1}, any test statistic constructed from $\widehat{\rho}(\tau,\tau',l,r)$, such as $S_T$ and $W_T$, is rotation-invariant. This property is crucial, as it guarantees that the decision rules of tests based on $S_T$ and $W_T$ remain unchanged regardless of the particular representation adopted for the circular time series. In contrast, nonrotation-invariant procedures can yield misleading conclusions about serial independence, since their $p$-values may depend on the chosen circular representation.
   	
\section{Asymptotic properties of the statistics}\label{sectionasymptotics}

    This section is devoted to examining the asymptotic behavior of the proposed statistics.
	
\subsection{Asymptotic behavior of the statistics under known circular quantiles}\label{subsectionad1}

    We now investigate the asymptotic behaviour of the CQA estimator introduced in Section~\ref{sectionbackground} under the null hypothesis that $\{\Theta_t, t \in \mathbb{Z}\}$ is an i.i.d.\ sequence of circular random variables. Note that, in applications, the circular quantile $q_p$ is usually unknown and must be estimated from the data in order to construct the sample CQA. For clarity of exposition, however, it is convenient to first analyse a theoretical setting in which $q_p$ is treated as known. This intermediate step separates the intrinsic large-sample properties of the CQA-based statistics, driven by the probabilistic structure of $\{\Theta_t, t \in \mathbb{Z}\}$ and the chosen quantile levels, from the additional layer of variability created by quantile estimation. A subsequent section will then address the more realistic case in which $q_p$ is replaced by an appropriate sample-based estimator.

Under the assumption that the circular quantiles $q_p$ are known for all $p \in (0,1)$, we first introduce CQA estimators that use the true quantiles as inputs. For a fixed lag $l \in \mathbb{Z}$, probability levels $(\tau,\tau') \in (0,1)^2$, and radius $r \in (0,\pi)$, define
\begin{equation*}
\widetilde{\rho}(\tau,\tau',l,r)
=
\frac{
\widetilde{P}\big(\Theta_t \in A_{\tau,r},\, \Theta_{t+l} \in A_{\tau',r}\big)
-
\widetilde{P}\big(\Theta_t \in A_{\tau,r}\big)\,
\widetilde{P}\big(\Theta_{t+l} \in A_{\tau',r}\big)
}{
\Big[
\widetilde{P}\big(\Theta_t \in A_{\tau,r}\big)\,
\widetilde{P}\big(\Theta_{t+l} \in A_{\tau',r}\big)\,
\Big(1-\widetilde{P}\big(\Theta_t \in A_{\tau,r}\big)\Big)\,
\Big(1-\widetilde{P}\big(\Theta_{t+l} \in A_{\tau',r}\big)\Big)
\Big]^{1/2}
}.
\end{equation*}
\noindent where the quantities in the numerator and denominator are obtained from the $T$-length circular time series $\boldsymbol{\Theta}_T = (\theta_1, \theta_2,\ldots,\theta_T)$ via
\begin{align*}
\widetilde{P}(\Theta_t \in A_{\tau,r})
&=
\frac{1}{T}\sum_{t=1}^{T}
I\{\theta_t \in A_{\tau,r}\},\\[0.2cm]
\widetilde{P}(\Theta_t \in A_{\tau,r},\, \Theta_{t+l} \in A_{\tau',r})
&=
\frac{1}{T}\sum_{t=1}^{T-l}
I\{\theta_t \in A_{\tau,r}\}\,
I\{\theta_{t+l} \in A_{\tau',r}\}.
\end{align*}

Let us now consider the following assumptions: 
\begin{enumerate}[label=\textbf{(A\arabic*)}]
\item\label{aiid} The realization $\boldsymbol{\Theta}_T = (\theta_1, \theta_2,\ldots,\theta_T)$ consists of i.i.d. circular random variables, generated from the stochastic process $\{\Theta_t, t \in \mathbb{Z}\}$.
\item\label{aunique}
The common distribution of the random variables
in the process $\{\Theta_t,t\in\mathbb{Z}\}$ has a continuous,
bounded density $f$ on the unit circle and admits a unique
median direction $\phi_\text{m}\in[0,2\pi)$ satisfying $f(\phi_\text{m})>f\bigl((\phi_\text{m}+\pi)\bmod 2\pi\bigr)$. 

\item\label{abounded}
The density $f$ is bounded away from zero, that is, there exists a constant $C>0$ such that
$f(\beta) \ge C$ for all $\beta \in [0, 2\pi)$.
\end{enumerate}

Assumption~\ref{aiid} corresponds to the null hypothesis of serial independence. Assumption~\ref{aunique} imposes mild regularity conditions on the density $f$, namely continuity and boundedness, together with uniqueness of the median direction. The additional density inequality ensures positive local curvature of the population median objective and, under the i.i.d.\ assumption, root-$T$ consistency of the empirical median direction, as established in the Supplement. This provides the median-rate condition used in the projection-quantile argument of \citet{ley2014new}, whose projection quantiles determine the circular quantile centers adopted in this paper (see Section~\ref{subsectioncq}). Assumption~\ref{abounded} ensures that CQA exists for all possible arc centers and radii, since a circular density that is bounded away from zero guarantees that the probabilities $P\big(\Theta_{t} \in A_{\tau,r}\big)$ and $P\big(\Theta_{t+l} \in A_{\tau',r}\big)$ are strictly between $0$ and $1$ for all $\tau, \tau' \in (0,1)$ and $r \in (0,\pi)$.

We now state the asymptotic distribution of the CQA estimator when the circular quantiles are known.

\begin{theorem}\label{th1}
Let $\boldsymbol{\Theta}_T = (\theta_1, \theta_2,\ldots,\theta_T)$ be a realization of the stochastic process \(\{\Theta_t, t \in \mathbb{Z}\}\) and fix $(\tau, \tau') \in (0,1)^2$, $r \in (0,\pi)$, and a lag $l \geq 1$. Suppose that Assumptions~\ref{aiid}, \ref{aunique} and~\ref{abounded} hold. Then, as $T \to \infty$,
\begin{equation*}
\sqrt{T}\widetilde{\rho}(\tau, \tau', l, r)\xrightarrow{d}\mathcal{N}\left(0,\, 1\right).
\end{equation*}

\end{theorem}

The notation \(\xrightarrow{d}\) above denotes convergence in distribution.

To analyze the asymptotic behavior of the supremum-type statistic $S_T(\tau, \tau', l)$ introduced in Equation \eqref{ss}, for simplicity, and because this mirrors the implementation used in practice, we work with a corresponding discretized version, again assuming that the quantile $q_p$ is fully known. Thus, we consider a set of $R$ radii, $\mathcal{R} = \{r_1, r_2, \ldots, r_R\}\subset (0,\pi)$, and define
\begin{equation}\label{sm}
\widetilde{M}_T(\tau, \tau', l) = \sup_{r \in \mathcal{R}} \big|\widetilde{\rho}(\tau,\tau',l,r)\big|=\max_{1\le k\le R} \big|\widetilde{\rho}(\tau,\tau',l,r_k)\big|.
\end{equation}

\begin{theorem}\label{th2}
Let $\boldsymbol{\Theta}_T = (\theta_1, \theta_2,\ldots,\theta_T)$ be a realization of the stochastic process $\{\Theta_t, t \in \mathbb{Z}\}$ and fix $(\tau,\tau') \in (0,1)^2$, a lag $l \ge 1$, and a finite set of radii $\mathcal{R} = \{r_1,\ldots,r_R\} \subset (0,\pi)$. 
Define the statistic $\widetilde{M}_T(\tau,\tau',l)$ as in Equation \eqref{sm}. Suppose that Assumptions~\ref{aiid}, \ref{aunique} and~\ref{abounded} hold. Then, as $T \to \infty$,
\[
\sqrt{T}\,\widetilde{M}_T(\tau,\tau',l)
\xrightarrow{d}
\max_{1 \le k \le R} |V_k|,
\]
where $\boldsymbol{V}=(V_1,\ldots,V_R)' \sim \mathcal{N}(\mathbf{0}_R,\Sigma)$ for some covariance matrix $\Sigma$, and $\mathbf{0}_R$ denotes the $R$-dimensional zero vector.
\end{theorem}

The explicit expression for the asymptotic covariance matrix $\Sigma$ is provided in the proof, but is omitted here for brevity. 

To study the asymptotic behavior of the omnibus statistic $W_T(l)$ in Equation \eqref{so}, we again adopt a (nonnormalized) discretized version that matches the implementation used in practice, and continue to work under the simplifying assumption that $q_p$ is known. 
Specifically, consider a collection of $P$ quantile levels $\mathcal{T} = \{\tau_1,\ldots,\tau_P\} \subset (0,1)$ and form the statistic
\begin{equation}\label{sod}
\widetilde{Q}_T(l) 
= \sum_{i=1}^{P} \sum_{j=1}^{P} \widetilde{M}_T(\tau_i,\tau_j,l).
\end{equation}

\begin{theorem}\label{th3}
Let $\boldsymbol{\Theta}_T = (\theta_1, \theta_2,\ldots,\theta_T)$ be a realization of the stochastic process $\{\Theta_t, t \in \mathbb{Z}\}$ and fix a lag $l \ge 1$, a finite set of radii $\mathcal{R} = \{r_1,\ldots,r_R\} \subset (0,\pi)$, and a finite set of quantile levels $\mathcal{T} = \{\tau_1,\ldots,\tau_P\} \subset (0,1)$. 
Define the statistic $\widetilde{Q}_T(l)$ as in Equation \eqref{sod}. Suppose that Assumptions~\ref{aiid}, \ref{aunique} and~\ref{abounded} hold. Then, as $T \to \infty$,
\[
\sqrt{T}\,\widetilde{Q}_T(l)
\xrightarrow{d}
\sum_{m=1}^{P^2}
\max_{1 \le k \le R} \big|G_{m,k}\big|,
\]
where $\big(G_{m,1},\ldots,G_{m,R}\big)'$, $m=1,\ldots,P^2$, are the $P^2$ subvectors of a zero-mean multivariate normal vector
\[
\boldsymbol{G} = (G_{1,1},\ldots,G_{1,R},\ldots,G_{P^2,1},\ldots,G_{P^2,R})'
\sim \mathcal{N}(\mathbf{0}_{P^2R},\Sigma_G),
\]
for some covariance matrix $\Sigma_G$.
\end{theorem}

The explicit expression for the asymptotic covariance matrix $\Sigma_G$ is provided in the proof.

\subsection{Asymptotic behavior of the statistics under unknown circular quantiles}\label{subsectionad2}

In most applications, the circular quantile $q_p$, $p \in (0,1)$, is unknown and must be estimated from the circular time series $\boldsymbol{\Theta}_T = (\theta_1, \theta_2,\ldots,\theta_T)$. For the quantile notion adopted in this paper (see Section~\ref{subsectioncq}), we first estimate the median direction by $\widehat{\phi}_{\text{m}}$ and the corresponding projection quantile by $\widehat{c}_\tau$. Then, assuming we consider $q_{\tau} = q_{\tau}^+$ (the construction for $q_{\tau}^-$ is analogous), the estimator of the circular quantile is

\[
\widehat{q}_{\tau}^+ \;=\; \bigl(\widehat{\phi}_{\text{m}} + \arccos(\widehat{c}_\tau)\bigr) \bmod 2\pi.
\]

Based on this estimator of the circular quantile, the sample CQA is then constructed as described in Section~\ref{subsectioncqats}.

The estimator $\widehat{\phi}_{\text{m}}$ is defined as $\widehat{\phi}_{\text{m}} = \argmin_{\alpha \in [0, 2\pi)} \frac{1}{T}\sum_{t=1}^T d_{\text{GC}}\bigl(\theta_t, \alpha\bigr)$. To provide the form of $\widehat{c}_\tau$, we consider the unit vector realization $\boldsymbol{\mathfrak{X}}_T = \big(\boldsymbol{x}_1, \boldsymbol{x}_2,\ldots,\boldsymbol{x}_T\big)$, with $\boldsymbol{x}_t = (\cos\theta_t, \sin\theta_t)'$, $t = 1,\ldots,T$. With this sample representation, $\widehat{c}_\tau$ is defined as $\widehat{c}_\tau = \argmin_{c \in [-1, 1]}\frac{1}{T}\sum_{t=1}^T \psi_\tau(\boldsymbol{x}_t' \widehat{\boldsymbol{\mu}}_\text{m} - c)$, where $\widehat{\boldsymbol{\mu}}_\text{m} = (\cos\widehat{\phi}_{\text{m}}, \sin\widehat{\phi}_{\text{m}})'$. Properties of the estimator $\widehat{c}_\tau$ are provided in \citet{ley2014new}. 

We can now state a version of Theorem~\ref{th1} that accounts for the estimation of circular quantiles.

\begin{theorem}\label{th4}
Let $\boldsymbol{\Theta}_T = (\theta_1, \theta_2,\ldots,\theta_T)$ be a realization of the stochastic process \(\{\Theta_t, t \in \mathbb{Z}\}\) and fix $(\tau, \tau') \in (0,1)^2$, $r \in (0,\pi)$, and a lag $l \geq 1$. For $p \in (0,1)$ set $q_p=q_p^+$ so $\widehat{q}_p=\widehat{q}_p^+$. Suppose that Assumptions~\ref{aiid}, \ref{aunique} and~\ref{abounded} hold. Then \(\widehat{\rho}(\tau, \tau', l, r)\) satisfies Theorem \ref{th1} in place of \(\widetilde{\rho}(\tau, \tau', l, r)\). 
\end{theorem}

Theorem~\ref{th4} ensures that, under Assumptions~\ref{aiid}, \ref{aunique} and~\ref{abounded}, any inferential procedure (for example, confidence regions or testing rules) developed for \(\widetilde{\rho}(\tau, \tau', l, r)\) continues to be asymptotically valid when \(\widetilde{\rho}(\tau, \tau', l, r)\) is replaced by \(\widehat{\rho}(\tau, \tau', l, r)\).

Similar results apply to the corresponding versions of the statistics \(\widetilde{M}_T(\tau, \tau', l)\) and \(\widetilde{Q}_T(l)\) when the circular quantiles are unknown and must be estimated. Specifically, for \(\tau, \tau' \in (0,1)\), a collection of radii \(\mathcal{R} = \{r_1, r_2, \ldots, r_R\} \subset (0,\pi)\), and a fixed lag \(l\), we have
\begin{equation*}
\widehat{M}_T(\tau, \tau', l) 
= \sup_{r \in \mathcal{R}} \bigl|\widehat{\rho}(\tau,\tau',l,r)\bigr|
= \max_{1 \le k \le R} \bigl|\widehat{\rho}(\tau,\tau',l,r_k)\bigr|.
\end{equation*}

Moreover, given a set of quantile levels \(\mathcal{T} = \{\tau_1, \tau_2, \ldots, \tau_P\}\subset (0,1)\), we have
\begin{equation*}
\widehat{Q}_T(l) 
= \sum_{i=1}^{P} \sum_{j=1}^{P} \widehat{M}_T(\tau_i,\tau_j,l).
\end{equation*}

\begin{theorem}\label{th5}
Let $\boldsymbol{\Theta}_T = (\theta_1, \theta_2,\ldots,\theta_T)$ be a realization of the stochastic process $\{\Theta_t, t \in \mathbb{Z}\}$ and fix $(\tau,\tau') \in (0,1)^2$, a lag $l \ge 1$, and a finite set of radii $\mathcal{R} = \{r_1,\ldots,r_R\} \subset (0,\pi)$. For $p \in (0,1)$ set $q_p=q_p^+$ so $\widehat{q}_p=\widehat{q}_p^+$. Given $r \in \mathcal{R}$, define $\widehat{\rho}(\tau, \tau', l, r)$ as in Section~\ref{subsectioncqats}. Suppose that Assumptions~\ref{aiid}, \ref{aunique} and~\ref{abounded} hold. Then $\widehat{M}_T(\tau,\tau',l)$ satisfies Theorem \ref{th2} in place of $\widetilde{M}_T(\tau,\tau',l)$. 
\end{theorem}

\begin{theorem}\label{th6}
Let $\boldsymbol{\Theta}_T = (\theta_1, \theta_2,\ldots,\theta_T)$ be a realization of the stochastic process $\{\Theta_t, t \in \mathbb{Z}\}$ and fix a lag $l \ge 1$, a finite set of radii $\mathcal{R} = \{r_1,\ldots,r_R\} \subset (0,\pi)$, and a finite set of quantile levels $\mathcal{T} = \{\tau_1,\ldots,\tau_P\} \subset (0,1)$. For $p \in (0,1)$ set $q_p=q_p^+$ so $\widehat{q}_p=\widehat{q}_p^+$. Given $\tau, \tau' \in \mathcal{T}$ and $r \in \mathcal{R}$, define $\widehat{\rho}(\tau, \tau', l, r)$ as in Section~\ref{subsectioncqats}. Suppose that Assumptions~\ref{aiid}, \ref{aunique} and~\ref{abounded} hold. Then $\widehat{Q}_T(l)$ satisfies Theorem \ref{th3} in place of $\widetilde{Q}_T(l)$. 
\end{theorem}

\subsection{Consistency of the CQA estimator and the omnibus statistic}\label{subsectionad3}

We now establish the asymptotic consistency of the statistics $\widehat{\rho}(\tau,\tau',l, r)$, $\widehat{M}_T(\tau, \tau', l)$ and $\widehat{Q}_T(l)$. For this purpose, we introduce the following assumption:
\begin{enumerate}[label=\textbf{(A\arabic*)},resume]
\item\label{asse} The realization $\boldsymbol{\Theta}_T=(\theta_1,\ldots,\theta_T)$ is generated by a strictly stationary and ergodic stochastic process $\{\Theta_t, t\in\mathbb{Z}\}$.
\end{enumerate}

\begin{theorem}\label{th7}
Let $\boldsymbol{\Theta}_T = (\theta_1, \theta_2,\ldots,\theta_T)$ be a realization of the stochastic process \(\{\Theta_t, t \in \mathbb{Z}\}\) and fix $(\tau, \tau') \in (0,1)^2$, $r \in (0,\pi)$, and a lag $l \geq 1$. For $p \in (0,1)$ set $q_p=q_p^+$ so $\widehat{q}_p=\widehat{q}_p^+$. Suppose that Assumptions~\ref{aunique}, \ref{abounded}, and~\ref{asse} hold. Then $\widehat{\rho}(\tau,\tau',l,r)\xrightarrow{p}
\rho(\tau,\tau',l,r)$ as $T\to\infty$. In addition, for 
$\mathcal{R}=\{r_1,\ldots,r_R\}\subset(0,\pi)$, the statistic $\widehat{M}_T(\tau, \tau', l)$ satisfies $\widehat{M}_T(\tau, \tau', l)\xrightarrow{p} 
{M}(\tau, \tau', l)=\sup_{r \in \mathcal{R}} 
\big|\rho(\tau,\tau',l,r)\big|=\max_{1\le k\le R} \big|\rho(\tau,\tau',l,r_k)\big|$ as $T\to\infty$, and, for $\mathcal{T} = \{\tau_1,\ldots,\tau_P\} \subset (0,1)$,  the statistic $\widehat{Q}_T(l)$ satisfies $\widehat{Q}_T(l)\xrightarrow{p} 
{Q}(l)=\sum_{i,j=1}^{P}{M}(\tau_i,\tau_j,l)$ as 
$T\to\infty$.     
\end{theorem}


The notation \(\xrightarrow{p}\) above denotes convergence in probability. 

\smallskip

Unlike the preceding results, which require the derivation of root-$T$ limiting distributions, Theorem~7 establishes consistency only. Consequently, Assumption~\ref{aiid} can be relaxed to the weaker stationarity and ergodicity condition in Assumption~\ref{asse}. Under Assumptions~\ref{aunique}, \ref{abounded}, and \ref{asse}, the ergodic theorem ensures the convergence of the empirical criteria and probabilities involved in the construction of the estimators. The proof proceeds in two main steps. First, we establish the consistency of the estimated circular quantiles. Second, combining this result with the ergodic convergence of the empirical probabilities defining the CQA estimator, we show that the estimators based on estimated circular quantiles converge to their population counterparts.

   	\section{Testing for serial dependence}\label{sectiontesting}

    We employ the asymptotic theory developed in Section~\ref{sectionasymptotics} to build CQA-based tests aimed at detecting serial dependence in circular time series. Throughout, the null hypothesis is strong white noise, namely \(H_0:\{\Theta_t, t \in \mathbb{Z}\}\) is an i.i.d.\ sequence of circular random variables (Assumption~\ref{aiid}), which we compare to general alternatives under which serial dependence may arise at one or more lags. For simplicity, we focus on the omnibus statistic \(\widehat{Q}_T(l)\), since, in applications, one is typically concerned with aggregating information over a grid of probability levels and radii in order to be able to detect a wide variety of departures from the null hypothesis. In any case, Gaussian-type tests for the statistic \(\widehat{\rho}(\tau,\tau',l,r)\) are straightforward to formulate (see Section \ref{subsectionapp2}), and tests based on \(\widehat{M}_T(\tau, \tau', l)\) can be constructed in an analogous manner to those for \(\widehat{Q}_T(l)\). 

   Under Assumptions~\ref{aiid}, \ref{aunique}, and~\ref{abounded}, Theorem~\ref{th6} establishes that
\[
\sqrt{T}\,\widehat{Q}_T(l)
\xrightarrow{d}
\sum_{m=1}^{P^2}
\max_{1 \le k \le R} \bigl|G_{m,k}\bigr|,
\]
where \(\boldsymbol{G} = (G_{1,1},\ldots,G_{1,R},\ldots,G_{P^2,1},\ldots,G_{P^2,R})'
\sim \mathcal{N}(\mathbf{0}_{P^2R}, \Sigma_G)\). In practice, the covariance matrix \(\Sigma_G\) is unknown and needs to be inferred from the observed circular time series. To this end, consider
\[
\widehat{\boldsymbol{\rho}}_T(l)
=
\Bigl(
\widehat{\rho}(\tau_i,\tau_j,l,r_k)
\Bigr)_{1\leq i,j\leq P,\ 1\leq k\leq R}
\in\mathbb{R}^{P^2R},
\]
the vector obtained by stacking the CQA estimators over the grids \(\mathcal{T}\) and \(\mathcal{R}\). Some arguments used in the proofs of Theorems~\ref{th3} and~\ref{th6} yield, under the null hypothesis,
\begin{equation*}
\sqrt{T}\,\widehat{\boldsymbol{\rho}}_T(l)\ \xrightarrow{d}\ \mathcal{N}(\mathbf{0}_{P^2R},\Sigma_\rho),
\end{equation*}
with \(\Sigma_G = \Sigma_\rho\) if the vector of CQA estimators is constructed considering the bijection specified in the proof of Theorem~\ref{th3}. A consistent estimator \(\widehat{\Sigma}_G\) can be constructed by obtaining a consistent estimator of the long-run covariance matrix of the process \(\{\boldsymbol{W}_t, t \in \mathbb{Z}\}\) (see the proof of Theorem~\ref{th3}).

Given the data, the random variable
\begin{equation*}
\sum_{m=1}^{P^2}
\max_{1 \le k \le R} \bigl|J_{m,k}\bigr|, \qquad \boldsymbol{J} = (J_{1,1},\ldots, J_{1,R},\ldots, J_{P^2,1},\ldots, J_{P^2,R})'
\sim \mathcal{N}(\mathbf{0}_{P^2R}, \widehat{\Sigma}_G),
\end{equation*}
then yields a consistent approximation to the null distribution of \(\sqrt{T}\,\widehat{Q}_T(l)\).

An asymptotically level-\(\alpha\) test rejects \(H_{0}\) whenever \(\sqrt{T}\,\widehat{Q}_T(l) > g_{1-\alpha}(l)\), where \(g_{1-\alpha}(l)\) denotes the empirical quantile of level \((1-\alpha)\) of \(\sum_{m=1}^{P^2}
\max_{1 \le k \le R} \bigl|J_{m,k}\bigr|\). By Theorem~\ref{th7}, 
\(\widehat{Q}_T(l)\xrightarrow{p}{Q}(l)\), 
so the resulting procedure is consistent against any fixed alternative satisfying 
\({Q}(l)>0\).

The discussion above deals with assessing serial dependence at a given lag \(l\). As in classical time series analysis, one could also devise portmanteau statistics by combining versions of \(\widehat{Q}_T(l)\) over several lags, and their asymptotic null behavior could be derived by suitably extending the fixed‑lag arguments already established. Although such multi‑lag procedures are compatible with our general framework, we deliberately restrict attention to fixed‑lag inference, since this setting underlies most practical assessments of serial dependence, for instance through serial dependence plots that inspect a collection of individual lags separately.

    \section{Simulation study}\label{sectionsimulations}

    We evaluate the finite-sample behavior of the CQA-based omnibus test through an extensive set of simulations. We begin by describing the key implementation steps of the test, followed by the introduction of established benchmark tests from the circular data analysis literature for comparison. The simulation experiments explore the empirical size of the proposed procedure across a range of i.i.d. scenarios and assess its statistical power under differing patterns of serial dependence. The consistency of the omnibus test is also examined empirically. 

    \subsection{Implementation details for the omnibus test}\label{subsectionimplementation}
     
    For the implementation of the test based on the statistic \(\widehat{Q}_T(l)\), we first note that, for each quantile level \(\tau\in(0,1)\), we consider two arc centers at \(\widehat{q}_{\tau}^{\,+}\) and \(\widehat{q}_{\tau}^{\,-}\), that is, at the estimators of the quantities \(q_{\tau}^+\) and \(q_{\tau}^-\) (see Section~\ref{subsectioncq}), respectively. As indicated in Section~\ref{subsectionad2}, these estimators are constructed from the estimators of the projection quantile \(\widehat{c}_\tau\) proposed by \cite{ley2014new} and from the classical estimator of the median direction \(\widehat{\phi}_{\mathrm{m}}\). Note that, although the methodology developed in this paper for the statistic \(\widehat{Q}_T(l)\) assumes, for simplicity, that each level \(\tau\) is associated with only one arc center (circular quantile) on the unit circle, all the results can be extended to the case of two arc centers for each \(\tau\). In fact, in the considered theoretical framework, this situation is equivalent to having a set \(\mathcal{T}\) with \(2P\) elements (and therefore \(2P\) arc centers on the unit circle), instead of the original one with \(P\) levels, for the construction of \(\widehat{Q}_T(l)\). In our implementation, we throughout consider \(\mathcal{T} = \{0.1, 0.5, 0.9\}\) and \(\mathcal{R} = \{0.3, 1.0, 1.7, 2.4\}\), since some preliminary analyses (not shown here for brevity) indicated that these grids are sufficient to obtain a suitable behavior of the omnibus test while keeping the test implementation fast.

    Given a fixed lag $l$, the omnibus statistic is computed from the vector $\widehat{\boldsymbol{\rho}}_T(l)$, obtained by stacking the corresponding CQA estimators in a fixed order, and the quantity $\sqrt{T}\,\widehat{Q}_T(l)$ is used as the basis for inference. To approximate the null distribution of $\sqrt{T}\,\widehat{Q}_T(l)$, we need to estimate the covariance matrix $\Sigma_G$ appearing in the Gaussian limit of $\sqrt{T}\,\widehat{\boldsymbol{\rho}}_T(l)$ (see Theorem~\ref{th3} and its proof). Under Assumption~\ref{aiid}, we have $\Sigma_G=\operatorname{Cov}(\boldsymbol{W}_0)$, where $\{\boldsymbol{W}_t,t\in\mathbb{Z}\}$ is the stochastic process introduced in the proof of Theorem~\ref{th3}. Therefore, an estimator $\widehat{\Sigma}_G$ of $\Sigma_G$ can be constructed from the observed vectors $\boldsymbol{W}_1,\ldots,\boldsymbol{W}_{T-l}$ by estimating their covariance matrix. In practical settings with short or moderate time series lengths, however, the dimension of the process $\{\boldsymbol{W}_t,t\in\mathbb{Z}\}$ may be comparable to, or even exceed, the number of available observations. For instance, with the parameter configuration considered above, the process has dimension 144. This leads to a high-dimensional covariance estimation problem, for which the empirical covariance matrix may be unstable. To alleviate this issue, we estimate $\Sigma_G$ using the Schäfer--Strimmer shrinkage covariance estimator \citep{schafer2005shrinkage}, which shrinks noisy empirical correlations toward zero and thereby improves estimation accuracy and numerical stability. The estimator is computed via the function \texttt{cov.shrink()} in the \texttt{R} package \textbf{corpcor} \citep{corpcor}. Once $\widehat{\Sigma}_G$ has been obtained, the $p$-value of the test is approximated as follows:

\begin{enumerate}
    \item Fix a number of Monte Carlo replicates $B$, and generate $B$ independent realizations from the multivariate normal distribution $\mathcal{N}(\mathbf{0}_{P^2R},\widehat{\Sigma}_G)$. Specifically, generate
    \[
    \boldsymbol{J}^{(b)}
    =
    \bigl(
    J_{1,1}^{(b)},\ldots,J_{1,R}^{(b)},
    \ldots,
    J_{P^2,1}^{(b)},\ldots,J_{P^2,R}^{(b)}
    \bigr)'
    \sim
    \mathcal{N}(\mathbf{0}_{P^2R},\widehat{\Sigma}_G),
    \qquad b=1,\ldots,B.
    \]
    \item For each replicate $b=1,\ldots,B$, compute $Q^{(b)}=\sum_{m=1}^{P^2}\max_{1\le k\le R}\bigl|J_{m,k}^{(b)}\bigr|$. 
    \item Approximate the $p$-value by $\left[ 1+\sum_{b=1}^{B} I\!\left\{Q^{(b)}\ge \sqrt{T}\,\widehat{Q}_T(l)\right\} \right] / (B+1$.
\end{enumerate}

Throughout the paper, we set $B=10000$.

    \subsection{Alternative approaches}\label{subsectionalternative}

    For comparison, we consider four alternative approaches: tests based on the classical circular correlation coefficients of \citet{jammalamadaka1988correlation} and \citet{mardia2000directional}, denoted JS and MJ, respectively; a distance correlation-based \citep{szekely2007} procedure adapted to multivariate time series by \citet{fokianos2018testing}, denoted DC; and a test based on the toroidal analogue of Kendall's $\tau$ proposed by \citet{zhan2019circular}, denoted ZMLS and described in Section~4 of that paper. Tests JS and MJ are implemented via the functions \texttt{circ.cor1()} and \texttt{circ.cor2()} in the \texttt{R} package \textbf{Directional} \citep{directional}, respectively. Test DC is implemented via the function \texttt{mADCFtest()} in the \texttt{R} package \textbf{dCovTS} \citep{dcovts}. Test ZMLS is implemented via the function \texttt{circ\_cor()} in the \texttt{R} package \textbf{BAMBI} \citep{bambi}.

    Although procedures JS, MJ, and ZMLS were originally developed for i.i.d.\ circular data, they can be naturally adapted to the temporal setting by testing independence between each observation and its lagged value. In our simulation study (Sections~\ref{subsectionsize} and \ref{subsectionpower}), this adaptation is implemented in a manner that preserves the validity of their asymptotic calibration. Method DC is a multivariate test of serial independence based on the auto-distance correlation matrix, and the $p$-value is obtained via resampling. To apply this method, the circular time series of angles, $\boldsymbol{\Theta}_T = (\theta_1, \theta_2, \ldots, \theta_T)$, is transformed into the corresponding bivariate time series of unit vectors, $\boldsymbol{\mathfrak{X}}_T = (\boldsymbol{x}_1, \boldsymbol{x}_2, \ldots, \boldsymbol{x}_T)$, with $\boldsymbol{x}_t = (\cos\theta_t, \sin\theta_t)'$, $t = 1, \ldots, T$. All four procedures are based on rotation-invariant statistics, making them suitable for circular time series.

   \subsection{Performance under the null hypothesis}\label{subsectionsize}
   
   The finite-sample size of the omnibus CQA test is examined under four distinct scenarios corresponding to the null hypothesis. Each scenario is characterized by a specific circular distribution, chosen to represent a broad range of distributional properties. In particular, we consider settings in which the process $\{\Theta_t, t \in \mathbb{Z}\}$ is i.i.d., with $\Theta_t$ following: (i) a von Mises distribution with mean direction $0$ and concentration parameter $0.5$, (ii) a cardioid distribution with mean direction $0$ and concentration parameter $0.2$, (iii) a wrapped normal distribution with mean direction $\pi/2$ and variance of the underlying real-valued normal distribution equal to $1.5$, and (iv) a wrapped Cauchy distribution with mean direction $\pi/2$ and concentration parameter $0.5$. A detailed description of these distributions is provided in Section~3.5 of \cite{mardia2000directional}. Note that all four distributions satisfy Assumptions~\ref{aunique} and \ref{abounded}. In particular, each has a unique median direction at its
   center of symmetry, where the density strictly exceeds its value at the antipodal direction. Data from these distributions can be simulated using functions in the \texttt{R} package \textbf{circular} \citep{circular}.
   
   Taken together, the four distributions provide a heterogeneous collection of unimodal white noise models on the circle. The first two distributions (von Mises with low concentration and cardioid) produce relatively diffuse laws with weak concentration around the mean direction, whereas the considered wrapped normal and wrapped Cauchy yield more concentrated densities. Beyond concentration, the models also differ in shape and tail behavior, ranging from smooth Gaussian-type laws to the heavier-tailed wrapped Cauchy, thereby offering a broad range of marginal characteristics. This diversity allows us to assess the size of the omnibus CQA test under circular marginals with varying concentration and distributional features while preserving temporal independence. For each scenario, we simulate \(N = 2000\) circular time series of length \(T\) from the corresponding i.i.d.\ model. The omnibus CQA statistic is then applied to each series to assess serial dependence at lag \(l = 1\). Method DC is implemented using a truncated kernel with bandwidth \(p = 1\) (so that only lag 1 contributes to the statistic), and the \(p\)-value is approximated via a wild bootstrap procedure. For the competing procedures JS, MJ, and ZMLS, which are formulated for i.i.d.\ bivariate samples, we construct independent lagged pairs by generating series of length \(2T\) and forming the disjoint pairs \((\theta_1,\theta_2), (\theta_3,\theta_4), \ldots\). This yields \(T\) nonoverlapping pairs, thereby matching the effective sample size used by the proposed method while respecting the assumptions underlying the alternative tests. 

   Empirical rejection rates for all procedures, for \(T = 100, 200, 500,\) and \(1000\), and significance levels \(\alpha = 0.05\) and \(\alpha = 0.01\), are reported in Table~\ref{tablenull}. The rejection rates of the proposed test are quite close to the nominal levels across all scenarios (0.045--0.055 for \(\alpha = 0.05\) and 0.007--0.012 for \(\alpha = 0.01\)), indicating that the test is well calibrated under the null hypothesis and providing empirical support for the theoretical results established in Theorems~\ref{th1}--\ref{th6}. Methods JS (0.043--0.062 for \(\alpha = 0.05\) and 0.007--0.017 for \(\alpha = 0.01\)) and DC (0.036--0.053 for \(\alpha = 0.05\) and 0.006--0.012 for \(\alpha = 0.01\)) also exhibit satisfactory size control. In contrast, method MJ produces zero rejection rates in all cases, whereas ZMLS displays substantial overrejection. Consequently, MJ and ZMLS are excluded from the subsequent power analyses.

\begin{table}[!htb]
\centering
\caption{\small Empirical rejection rates of five tests (lag $l=1$) for four settings under the null hypothesis, for different values of the series length $T$ and nominal levels $\alpha=0.05, 0.01$.}\label{tablenull}
\tabcolsep 0.042in
\begin{footnotesize}
\begin{tabular}{@{}lccccccccccccccccc@{}}
\toprule
& \multicolumn{8}{c}{Von Mises} & & \multicolumn{8}{c}{Cardioid} \\
\cmidrule(lr){2-9}\cmidrule(lr){11-18}
 & \multicolumn{2}{c}{$T = 100$} & \multicolumn{2}{c}{200} & \multicolumn{2}{c}{500} & \multicolumn{2}{c}{1000}
    & & \multicolumn{2}{c}{$T = 100$} & \multicolumn{2}{c}{200} & \multicolumn{2}{c}{500} & \multicolumn{2}{c}{1000} \\
\cmidrule(lr){2-3}\cmidrule(lr){4-5}\cmidrule(lr){6-7}\cmidrule(lr){8-9}
\cmidrule(lr){11-12}\cmidrule(lr){13-14}\cmidrule(lr){15-16}\cmidrule(lr){17-18}
Test & $\alpha=0.05$ & 0.01 & 0.05 & 0.01 & 0.05 & 0.01 & 0.05 & 0.01
         & & 0.05 & 0.01 & 0.05 & 0.01 & 0.05 & 0.01 & 0.05 & 0.01 \\
\midrule
CQA &   0.049   &   0.010   &  0.053 & 0.009     &  0.048    &  0.009   &  0.053    &   0.011  
         & & 0.051   &   0.012   &  0.051 & 0.010     &   0.055   &   0.012  &  0.050    &   0.010   \\
JS      &   0.053   &  0.011    &  0.056    &   0.011   &    0.043  &   0.010   &  0.046    & 0.008      
         &  &  0.057   &  0.017    &  0.058    &   0.011   &    0.056  & 0.009     &  0.062    &   0.014    \\
MJ     &   0.000 &   0.000   & 0.000     &   0.000   &   0.000   &   0.000   &  0.000    & 0.000      
         &  & 0.000   &   0.000   & 0.000     &   0.000   &  0.000    & 0.000     &   0.000   &   0.000    \\
ZMLS      &   0.102   &   0.046   &  0.152    &   0.082   &  0.240    &   0.125   &   0.345  & 0.230      
         &  &   0.160   &   0.070   &  0.250    &   0.149  &   0.401   &   0.289   &  0.548   &   0.437     \\
DC    &  0.049    &   0.008   &   0.047   & 0.012 &    0.051  &    0.010   &  0.051    &  0.009    
         & & 0.047    &   0.008   &   0.051   & 0.008 &  0.053    &   0.011    &   0.047   &     0.011    \\
\midrule
& \multicolumn{8}{c}{Wrapped normal} & & \multicolumn{8}{c}{Wrapped Cauchy} \\
\cmidrule(lr){2-9}\cmidrule(lr){11-18}
 & \multicolumn{2}{c}{$T = 100$} & \multicolumn{2}{c}{200} & \multicolumn{2}{c}{500} & \multicolumn{2}{c}{1000}
    & & \multicolumn{2}{c}{$T = 100$} & \multicolumn{2}{c}{200} & \multicolumn{2}{c}{500} & \multicolumn{2}{c}{1000} \\
\cmidrule(lr){2-3}\cmidrule(lr){4-5}\cmidrule(lr){6-7}\cmidrule(lr){8-9}
\cmidrule(lr){11-12}\cmidrule(lr){13-14}\cmidrule(lr){15-16}\cmidrule(lr){17-18}
Test & $\alpha=0.05$ & 0.01 & 0.05 & 0.01 & 0.05 & 0.01 & 0.05 & 0.01
         & & 0.05 & 0.01 & 0.05 & 0.01 & 0.05 & 0.01 & 0.05 & 0.01 \\
\midrule
CQA &   0.045   &   0.007   &   0.045   &  0.007    &   0.051   &  0.009    &  0.053    &   0.011   
         & & 0.047   & 0.008     &   0.046   &  0.007    &  0.051    &   0.009   &   0.050   &  0.007    \\
JS      &   0.053   &  0.009    &  0.053    &  0.011    &  0.052    &   0.010   &  0.052    &     0.008 
         & &  0.045  &   0.010   &   0.048   & 0.008     &   0.049  &   0.010   &   0.048   & 0.007     \\
MJ     &   0.000   &    0.000  & 0.000     &   0.000   &   0.000   &   0.000   &   0.000   &  0.000    
         & &  0.000  &   0.000   & 0.000     & 0.000     &   0.000   &   0.000   &  0.000    & 0.000      \\
ZMLS      &  0.190    &  0.098    &  0.287    &   0.180   &  0.466    &   0.337   &   0.604   &  0.499    
         & &  0.395  &   0.266   &   0.532   & 0.411     &   0.679   &   0.593   &   0.784   & 0.726     \\
DC    &   0.043   &  0.006    &   0.046   & 0.009      &  0.049    &   0.011   &   0.050   &  0.008    
         & & 0.040   &  0.006    & 0.036 & 0.007 & 0.051     &   0.012   &   0.044   &   0.007   \\
\bottomrule
\end{tabular}
\end{footnotesize}
\end{table}

    \subsection{Performance under the alternative hypothesis}\label{subsectionpower}

    To create scenarios in which the circular process exhibits serial dependence, we first adopt a copula-based construction based on a stationary D-vine copula time series model \citep{nagler2022stationary}. Given a lag $l \in \mathbb{Z}$, we consider a time series from a circular process $\{\Theta_t, t \in \mathbb{Z}\}$ with a specified marginal distribution and such that the pair $(\Theta_t, \Theta_{t+l})$ has a certain induced copula. The data generating mechanism is as follows: (i) simulate a realization from a strictly stationary process $\{U_t, t \in \mathbb{Z}\}$ with a standard uniform marginal distribution and whose joint distribution is specified through a D-vine copula construction \citep{bedford2002vines}, in which pair copulas describe the dependence between observations separated by different lags, and (ii) apply to the resulting observations the quantile function of the circular marginal distribution of interest. In the scenarios considered here, serial dependence is introduced primarily through the pair copula linking consecutive observations $(U_t,U_{t+1})$. Since copulas are invariant under increasing marginal transformations, the resulting circular process $\{\Theta_t, t \in \mathbb{Z}\}$ is strictly stationary and inherits the serial dependence structure induced by the underlying vine copula on the unit interval $[0,1]$. The first step of the above simulation scheme can be implemented using functions in the \texttt{R} package \textbf{tscopula} \citep{tscopula}.

    To analyze the power of the CQA-based test, we proceed as follows. We consider three choices for the copula of $(U_t,U_{t+1})$, namely, Student-$t$ copulas with 3, 6, and 10 degrees of freedom, denoted as $\nu$. The Student-$t$ copula provides a flexible and widely used family for modelling serial dependence, as it accommodates rich dependence structures through symmetric tail dependence, whose strength decreases as the degrees of freedom increase. Specifically, as $\nu$ tends to infinity, the Student-$t$ copula converges to the Gaussian copula, thereby spanning a broad range of practically relevant dependence patterns; see \cite{joe2014dependence} for further details on this copula family. We fix the series length at $T=200$, and, for each scenario, we study the power of the proposed test across a range of values of the copula correlation parameter, which determines the strength of serial dependence. The test is carried out for lag $l=1$, and the empirical power is computed as the proportion of rejections among 200 independent realizations at the significance level $\alpha=0.05$.

For each copula, two scenarios are considered:
\begin{inparaenum}[(i)]
\item the marginal distribution of the circular process is von Mises with mean direction $0$ and concentration parameter $1$, and
\item the marginal distribution of the circular process is wrapped Cauchy with mean direction $0$ and concentration parameter $0.3$.
\end{inparaenum}
The second scenario assesses the robustness of the proposed procedure under a substantially heavier-tailed circular distribution, providing a more challenging setting for detecting serial dependence. Since the competing test JS is formulated for i.i.d.\ bivariate samples, we construct approximately independent lagged pairs by generating series of length $20T$ and considering the pairs $(\theta_1,\theta_2),(\theta_{21},\theta_{22}),\ldots$. As in the previous analyses, test DC is implemented using a truncated kernel with bandwidth $p=1$, and the $p$-value is approximated via a wild bootstrap procedure.

\begin{figure}[!htb]
\centering
\includegraphics[width=0.80\textwidth]{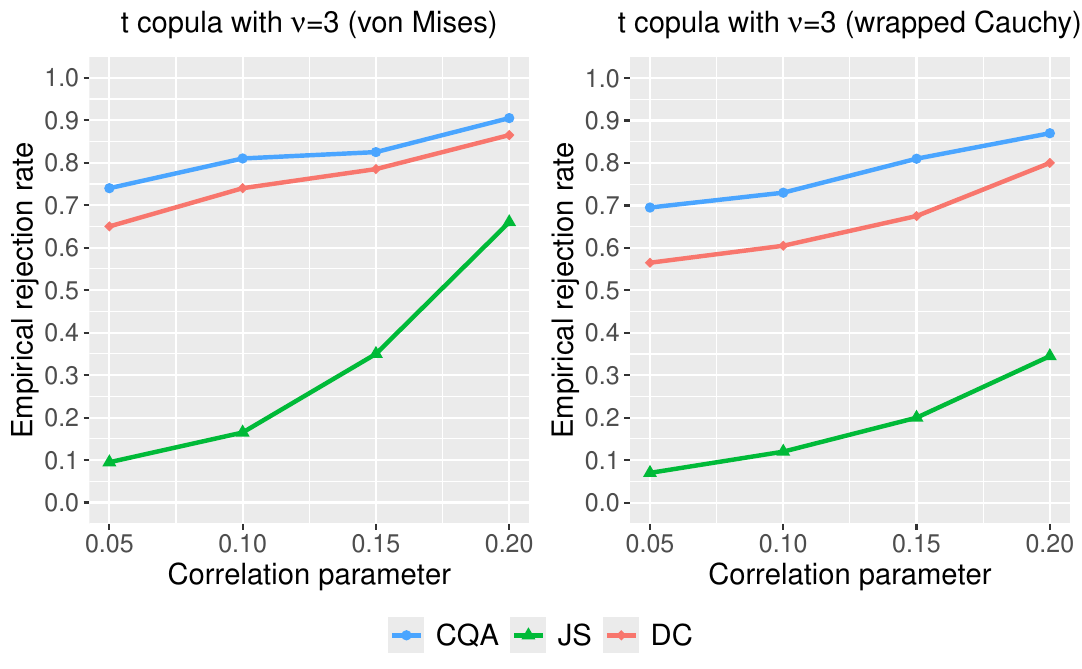}
\caption{\small Empirical rejection rates of three tests (lag $l=1$) for the scenario with the $t$ copula with $\nu=3$. Rejection rates are plotted as a function of the copula correlation parameter. A significance level of $\alpha=0.05$ is used.}\label{power_1}
\end{figure}

\begin{figure}[!htb]
\centering
\includegraphics[width=0.80\textwidth]{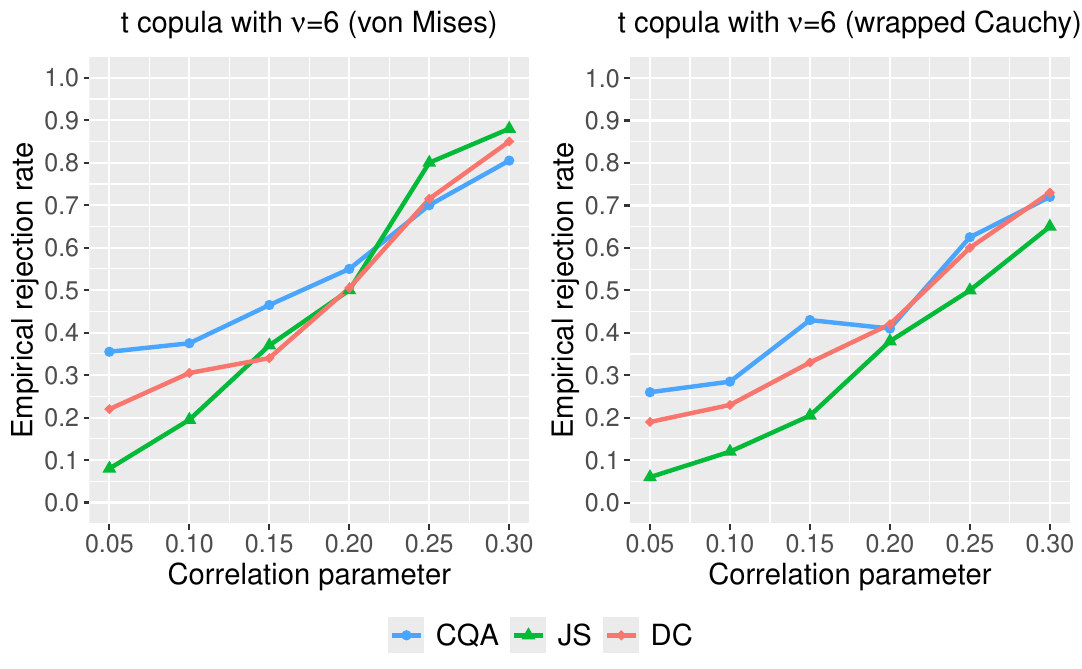}
\caption{\small Empirical rejection rates of three tests (lag $l=1$) for the scenario with the $t$ copula with $\nu=6$. Rejection rates are plotted as a function of the copula correlation parameter. A significance level of $\alpha=0.05$ is used.}\label{power_2}
\end{figure}

\begin{figure}[!htb]
\centering
\includegraphics[width=0.80\textwidth]{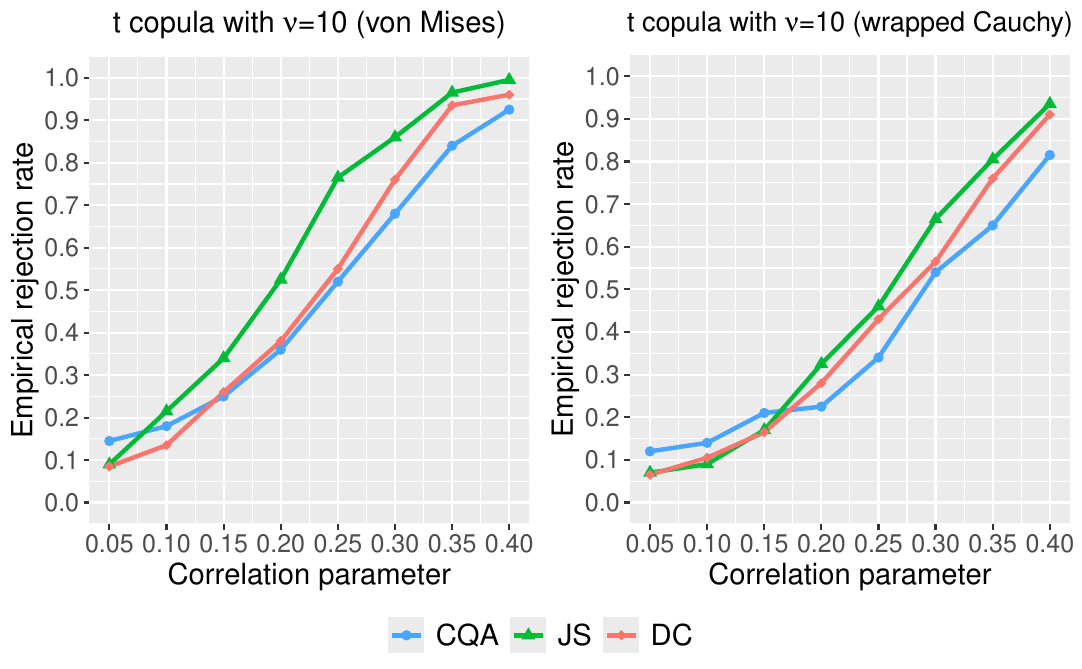}
\caption{\small Empirical rejection rates of three tests (lag $l=1$) for the scenario with the $t$ copula with $\nu=10$. Rejection rates are plotted as a function of the copula correlation parameter. A significance level of $\alpha=0.05$ is used.}\label{power_3}
\end{figure}

Empirical rejection rates are shown in Figures~\ref{power_1}, \ref{power_2}, and \ref{power_3}, with each figure corresponding to a different value of the degrees of freedom $\nu$ of the Student-$t$ copula and each panel representing a different marginal distribution. The rejection rates are plotted as a function of the copula correlation parameter.

We observe that, under strong tail dependence ($\nu=3$), the proposed omnibus test outperforms the competing tests for both marginal distributions (von Mises and wrapped Cauchy). Moreover, the test exhibits approximately the same performance across both marginals, in contrast to JS, whose performance substantially deteriorates when the von Mises distribution is replaced by the wrapped Cauchy distribution. Under moderate tail dependence ($\nu=6$), the proposed test remains competitive, outperforming the alternative tests for lower values of the copula correlation parameter and achieving results comparable to those of the distance correlation-based test for higher values of this parameter. The proposed test exhibits its weakest performance under near-Gaussian dependence (Figure~\ref{power_3}), where, as expected, JS generally achieves the highest rejection rates.


As an additional analysis, we investigate the performance of the proposed procedure under serial dependence generated by nonlinear real-valued time-series models. In particular, we consider self-exciting threshold autoregressive (SETAR) processes \citep{tong1990non}. Specifically, we generate realizations from a strictly stationary real-valued process $\{X_t,t\in\mathbb Z\}$ following a SETAR(1) model of the form
\[
X_t=
\begin{cases}
\delta X_{t-1}+\varepsilon_t,
& X_{t-1}<c,\\
-\delta X_{t-1}+\varepsilon_t,
& X_{t-1}\geq c,
\end{cases}
\]
where $\delta>0$ controls the autoregressive coefficients in the two regimes, $c$ is the threshold parameter, and $\{\varepsilon_t,t\in\mathbb Z\}$ is a sequence of independent standard Gaussian innovations. The resulting real-valued realizations are subsequently transformed into circular time series through $\Theta_t=2\arctan(X_t)+\pi$, which preserves strict stationarity and translates the dependence structure of the original process to the unit circle. We note that this constitutes a classical approach to constructing circular time series from real-valued processes; see, for instance, \cite{fisher1994time}. 

\begin{figure}[!htb]
\centering
\includegraphics[width=0.90\textwidth]{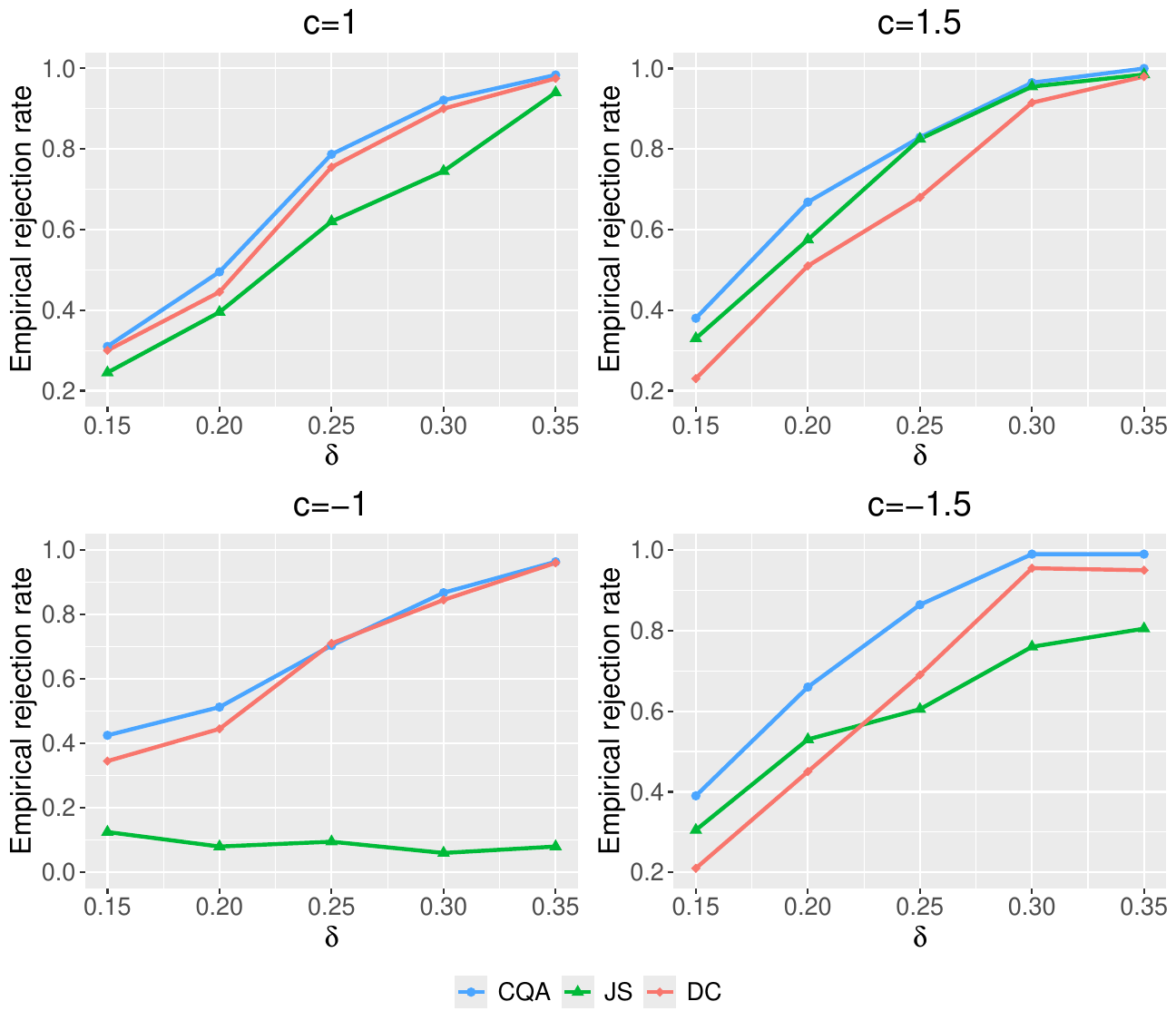}
\caption{\small Empirical rejection rates of three tests (lag $l=1$) under the SETAR(1)-based scenario, for different values of the threshold parameter $c$. Rejection rates are plotted as a function of $\delta$, which determines the autoregressive coefficients. A significance level of $\alpha=0.05$ is used.}\label{power_setar}
\end{figure}

In this additional power analysis, we consider several values of the parameter $\delta$. For each configuration, we generate 200 independent realizations of length $T=400$ and apply the proposed test at lag $l=1$. The empirical power at the significance level $\alpha=0.05$ is evaluated across different values of the threshold parameter $c$. The empirical rejection rates of the proposed test and its competitors are reported in Figure~\ref{power_setar}. We observe that the proposed test consistently achieves higher or comparable empirical power than the competing approaches across all considered values of $\delta$ and $c$, highlighting its strong ability to detect serial dependence in this additional setting. It is worth noting that test JS exhibits very low rejection rates when $c=-1$, highlighting the limitations of this procedure in detecting serial dependence in certain nonlinear settings.  

\subsection{Examining the consistency of the omnibus test}\label{subsectionconsistency}

\begin{figure}[!htb]
\centering
\includegraphics[width=0.90\textwidth]{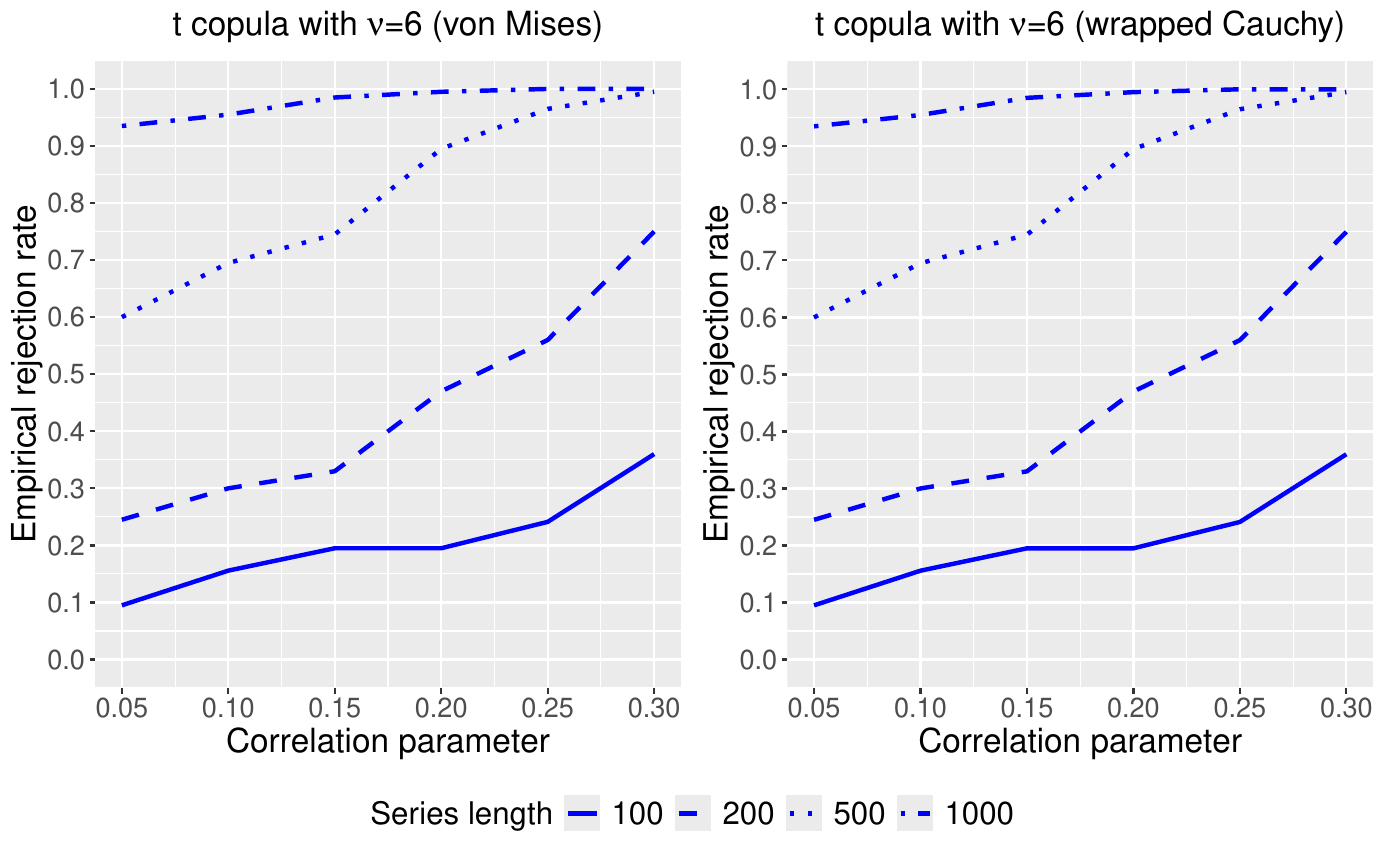}
\caption{\small Empirical rejection rates of the proposed omnibus test (lag $l=1$) for two settings under the alternative hypothesis, for different values of $T$. Rejection rates are plotted as a function of the copula correlation parameter. A significance level of $\alpha=0.05$ is used.}\label{powert}
\end{figure}

We next investigate the empirical power of the proposed omnibus test as a function of the series length $T$. To this end, we extend the previous copula-based simulation study for the CQA test by varying $T$ while keeping all other simulation settings fixed. For brevity, we report results only for the Student-$t$ copula with 6 degrees of freedom, considering both von Mises and wrapped Cauchy marginal distributions. Rejection rates across different dependence levels are displayed in Figure~\ref{powert}, whose left and right panels correspond to the von Mises and wrapped Cauchy marginals, respectively, for several values of $T$. As expected, the empirical power increases with the series length and approaches one as the dependence becomes stronger, providing empirical support for the consistency of the omnibus statistic established in Theorem~\ref{th7}.

\section{Real data applications}\label{sectionrealdata}

We present two applications of the proposed testing framework to circular time series of wind direction from different locations.

\subsection{Analyzing wind direction in the Italian Alps}\label{subsectionapp1}

\begin{figure}[!htb]
\centering
\includegraphics[width=0.75\textwidth]{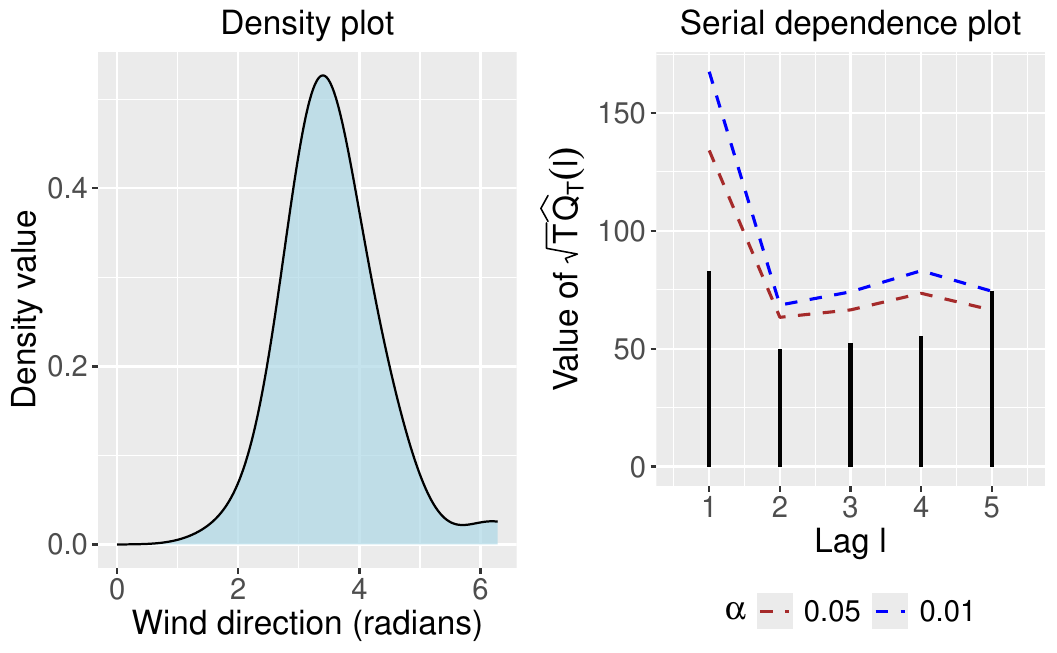}
\caption{Estimated density of the rotated daily time series of wind direction at Col De La Roa, using a rotation of $\pi$ (left panel) and values of $\sqrt{T}\,\widehat{Q}_T(l)$ for lags 1 to 5, together with the corresponding critical values for $\alpha=0.05$ and $\alpha=0.01$ (right panel), represented by the brown and blue curves, respectively.}\label{plotapp1}
\end{figure}

We analyze wind direction data collected at Col De La Roa, a weather station located in the Italian Alps. Specifically, we have 310 measurements of wind direction recorded from January 29, 2001, to March 31, 2001, with five measurements per day taken between 3:00 a.m. and 4:00 a.m. at 15-minute intervals \citep{agostinelli2007robust}. To construct a time series with daily observations, we consider the circular mean wind direction for each day (based on the corresponding five measurements), obtaining a circular time series of length $T=62$. The data are available through the \texttt{R} package \textbf{circular}. The left panel of Figure~\ref{plotapp1} displays the estimated density of the rotated time series, where a rotation of $\pi$ was applied for visualization convenience. We observe that the density is unimodal. The unimodality of this density is a sufficient condition for the existence of a unique median direction; see Assumption~\ref{aunique}. We also checked empirically that the estimated density at the sample median exceeds its value at the antipode, supporting the additional density inequality in
Assumption~\ref{aunique}. Moreover, this density assigns positive probability to essentially every region of the unit
circle, suggesting that Assumption~\ref{abounded} is satisfied.

The proposed omnibus test is applied to the circular time series to examine serial dependence for lags $l = 1, \dots, 5$. The implementation details follow those described in Section~\ref{subsectionimplementation}. Assessing such dependence is a standard step in circular time series analysis, commonly performed before model fitting to evaluate temporal structure, inform model choice, and explore potential persistence patterns across several lags. The right panel of Figure~\ref{plotapp1} displays the computed values of the test statistic $\sqrt{T}\,\widehat{Q}_T(l)$ for each lag, together with the corresponding critical values for $\alpha = 0.05$ (brown dashed line) and $\alpha = 0.01$ (blue dashed line). The corresponding $p$-values are given in Table~\ref{pval1}.

\begin{table}
\centering
\begin{tabular}{cccccc}
\hline 
Lag $l$   & 1 & 2 & 3 & 4 & 5 \\ 
$p$-value & 0.335  & 0.692  & 0.513 & 0.479  & 0.008 \\ \hline 
\end{tabular}
\caption{The $p$-values for the test based on $\sqrt{T}\,\widehat{Q}_T(l)$ for lags 1 to 5.}
\label{pval1}
\end{table}

We observe that the null hypothesis of an i.i.d.\ circular time series is not rejected at lags $l=1,\ldots,4$ for either significance level $\alpha=0.05$ or $\alpha=0.01$. The null hypothesis is rejected only at lag $l=5$. Since this rejection occurs in isolation and is not accompanied by evidence of serial dependence at the preceding lags, it should be interpreted with caution. Overall, the results provide little evidence against the hypothesis that the Col De La Roa daily wind direction series behaves as a circular white noise process. Consequently, there appears to be little temporal dependence to exploit for modelling or forecasting purposes, suggesting that more elaborate circular time series models are unlikely to yield substantial improvements over an independence model for this time series.

\subsection{Analyzing wind direction in British Columbia}\label{subsectionapp2}

\begin{figure}[!htb]
\centering
\includegraphics[width=0.75\textwidth]{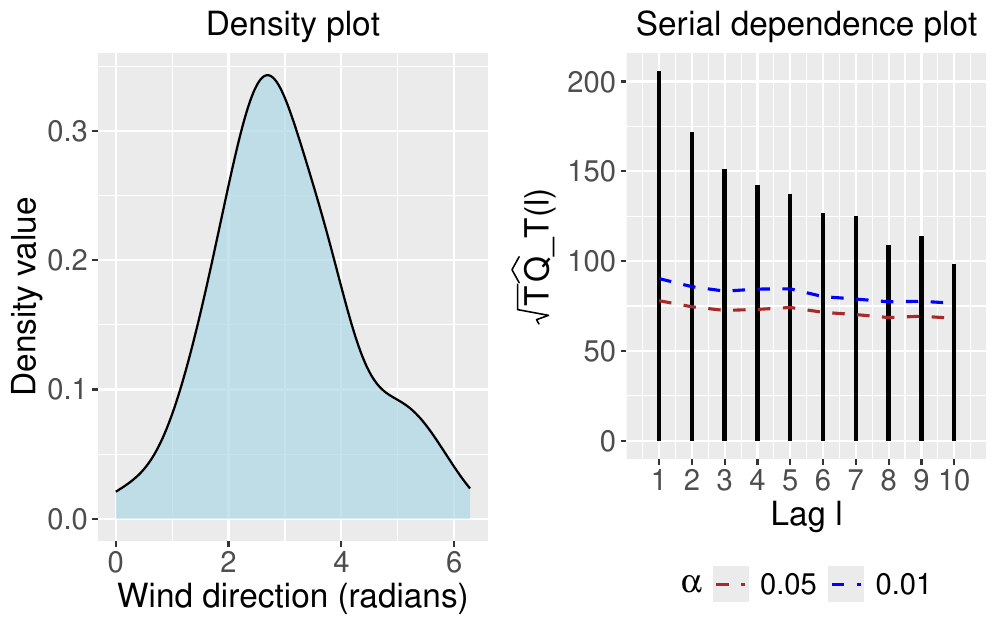}
\caption{Estimated density of the hourly time series of wind direction at Saturna Island (left panel), and values of $\sqrt{T}\,\widehat{Q}_T(l)$ for lags 1 to 10, together with the corresponding critical values for $\alpha = 0.05$ and $\alpha = 0.01$ (right panel), represented by the brown and blue curves, respectively.}\label{plotapp2}
\end{figure}

We study wind direction data collected at Saturna Island, British Columbia, the westernmost province of Canada. Specifically, we have 239 measurements of wind direction recorded from October 1, 2016, to October 10, 2016, with 24 measurements per day (23 on October 10) taken at hourly intervals, yielding a total of 239 observations. A severe storm occurred during October 4--7, causing pronounced fluctuations in wind direction. To avoid structural breaks in the series induced by the storm and its aftermath, we restrict attention to the data up to and including October 7 (removing the post-storm observations), so that the resulting time series has length $T = 168$. This choice is further supported by the fact that, during the storm period, the distribution of wind direction approximately preserves the same mean and median directions as in the pre-storm period, whereas the post-storm regime exhibits markedly different values for these summary measures, suggesting that a genuine shift in the prevailing wind pattern occurs only after the storm has passed. The data are available through the \texttt{R} package \textbf{BAMBI}~\citep{bambi}. The left panel of Figure~\ref{plotapp2} displays the estimated density of this circular time series. We observe that the density is unimodal, implying the existence
of a unique median direction (see Assumption~\ref{aunique}). We also checked empirically that the estimated density at the sample median exceeds its value at the antipode, corroborating the additional density inequality in
Assumption~\ref{aunique}. In addition, the estimated density assigns positive probability to every region of the unit
circle, suggesting that Assumption~\ref{abounded} is satisfied.

As in Section~\ref{subsectionapp1}, we apply the proposed omnibus test to the circular time series to examine serial dependence, following the implementation details in Section~\ref{subsectionimplementation}. In this case, due to the longer series length, we consider lags $l = 1, \dots, 10$. The values of the test statistic $\sqrt{T}\,\widehat{Q}_T(l)$ for each lag, together with the corresponding critical values for $\alpha = 0.01$ and $\alpha = 0.05$, are shown in the right panel of Figure~\ref{plotapp2} (the associated $p$-values are zero for all lags). We observe that serial independence is strongly rejected at all lags between 1 and 10. Moreover, the dependence is strongest at lag $l=1$ and then decays slowly as the lag increases, indicating a persistent serial dependence structure in the hourly wind directions. This pattern has important implications for subsequent modelling and forecasting. For instance, if one wishes to fit a parametric circular time series model for wind direction, the dependence structure revealed in Figure~\ref{plotapp2} suggests that models incorporating several lags may be appropriate, and that further analysis would be needed to determine which specific lags should be included. More broadly, the strong and persistent departures from white noise highlight the practical relevance of using flexible, CQA-based tools when exploring temporal structure in wind direction time series.

The above analyses focus on the omnibus quantity $\widehat{Q}_T(l)$ to test for serial dependence at lag $l \in \mathbb{Z}$. This quantity is a function of the CQA statistics $\widehat{\rho}(\tau_i, \tau_j, l, r_k)$, whose values are straightforward to interpret. Therefore, when serial independence is rejected at lag $l$ through $\widehat{Q}_T(l)$, it is interesting to analyze for which values of $\widehat{\rho}(\tau_i, \tau_j, l, r_k)$ independence is also rejected, together with the corresponding strength of the dependence. In this regard, note that, if Assumptions~\ref{aiid}--\ref{abounded} hold, Theorem~\ref{th4} implies that, under serial independence, for all $i, j, k$, $\sqrt{T}\,\widehat{\rho}(\tau_i,\tau_j,l,r_k) \xrightarrow{d} \mathcal{N}\bigl(0,1\bigr)$. Consequently, an asymptotically level-$\alpha$ test rejects the null hypothesis for large values of the statistic $\sqrt{T}\,\widehat{\rho}(\tau_i,\tau_j,l,r_k)$. In particular, rejecting the null hypothesis whenever $\left|
\sqrt{T}\,\widehat{\rho}(\tau_i,\tau_j,l,r_k)\right|\;>\;z_{1-\alpha/2}$, with $z_{1-\alpha/2}$ denoting the $(1-\alpha/2)$ quantile of the standard normal distribution, yields an asymptotically sized $\alpha$ test.   

Let us analyze the CQA estimates for the first lag, for which the omnibus statistic provides the strongest evidence of serial dependence. To this end, we run the above test with $l = 1$ over all considered combinations of quantile levels and radii. Among the CQA estimates for which serial independence is rejected, we focus, for illustration, on the four largest positive values of $\widehat{\rho}(\tau_i, \tau_j, 1, r_k)$ and on the four smallest (most negative) values of $\widehat{\rho}(\tau_i, \tau_j, 1, r_k)$. These values are summarized in Table~\ref{tablecqaestimates}, where the corresponding arc centers (given by circular quantiles) and radii are also reported.

\begin{table}[t]
\centering
\label{tablecqaestimates}
\begin{tabular}{cccc|cccc}
\hline
  \multicolumn{4}{c}{Positive CQA estimates} & \multicolumn{4}{c}{Negative CQA estimates} \\
\cline{1-4} \cline{5-8}
  Value & Center ($t$) & Center ($t+1$) & Radius &
   Value & Center ($t$) & Center ($t+1$) & Radius \\
\hline
0.69  & 5.11 & 5.11 & 1.00 & -0.65 & 1.92 & 5.11 & 1.70 \\
0.68  & 5.11 & 5.11 & 1.70 & -0.65 & 5.11 & 1.92 & 1.70 \\
0.67  & 2.79 & 2.79 & 1.70 & -0.58 & 3.67 & 0.47 & 1.70 \\
0.66  & 3.67 & 3.67 & 1.70 & -0.55 & 0.47 & 3.67 & 1.70 \\
\hline
\end{tabular}
\caption{Largest positive and negative CQA estimates at lag $1$ for the hourly wind direction time series at Saturna Island.}
\label{tablecqaestimates}
\end{table}

\begin{figure}[!htb]
\centering
\includegraphics[width=0.95\textwidth]{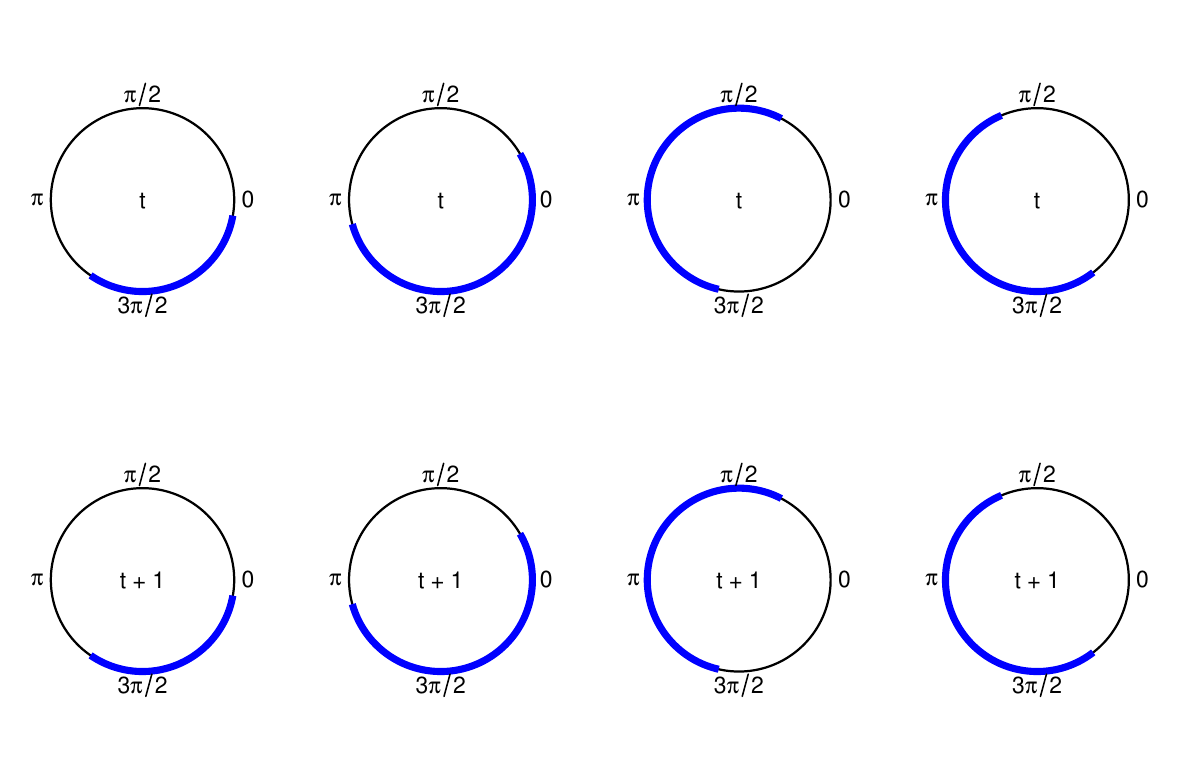}
\caption{One-step transitions for which $\widehat{\rho}(\tau_i, \tau_j, 1, r_k)$ is largest (positive) in the hourly time series of wind direction at Saturna Island. Each column represents a specific transition.}
\label{transitions1}
\end{figure}

\begin{figure}[!htb]
\centering
\includegraphics[width=0.95\textwidth]{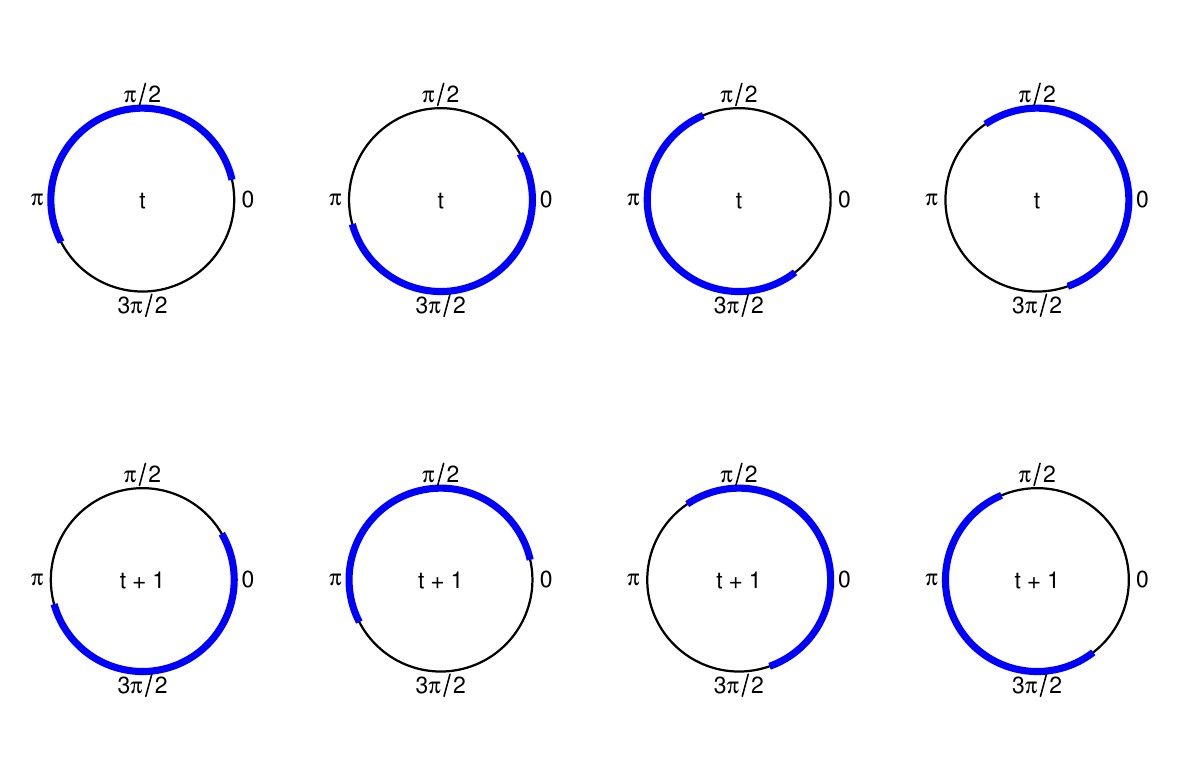}
\caption{One-step transitions for which $\widehat{\rho}(\tau_i, \tau_j, 1, r_k)$ is lowest (negative) in the hourly time series of wind direction at Saturna Island. Each column represents a specific transition.}
\label{transitions2}
\end{figure}

The quantities in Table~\ref{tablecqaestimates} are graphically summarized as one-step transitions in Figures~\ref{transitions1} and~\ref{transitions2}, corresponding to the positive and negative CQA estimates, respectively. Each column in each figure represents a specific transition between circular arcs at successive time points. Transitions in Figure~\ref{transitions1} have higher joint probability than they would under serial independence, whereas transitions in Figure~\ref{transitions2} have lower joint probability than under independence. Taken together, these diagrams reveal localized patterns of serial dependence that cannot be captured by classical circular correlation measures, which aggregate information globally and are primarily sensitive to linear-type associations. By contrast, CQA isolates dependence in selected regions of the marginal circular distribution, thereby providing a richer and more interpretable description of the underlying dynamics and underscoring its usefulness as a feature for assessing serial dependence in circular time series analysis.

\section{Discussion and conclusions}\label{sectiondiscussion}

This paper develops a new class of tests for serial independence in circular time series by embedding CQA into a formal hypothesis testing framework. By focusing on indicators of membership in quantile-centered circular arcs, the proposed omnibus statistic captures serial dependence that may be highly localized along the circle or driven by asymmetries across directions, while respecting the geometry of angular data.

The asymptotic theory derived for the sample CQA and for the aggregated omnibus statistic under the null hypothesis of circular white noise provides a rigorous basis for testing procedures and guarantees consistency under standard stationarity and ergodicity conditions. The limiting null distributions obtained for discretized collections of radii and quantile levels directly support the practical implementation of the tests, allowing accurate approximation of $p$-values without resorting to heavy resampling schemes.

A simulation study shows that the CQA-based omnibus test attains satisfactory empirical size across a wide variety of circular white noise designs and is able to detect complex forms of serial dependence. In particular, its performance compares favorably to rotation-invariant competitors based on classical circular correlation coefficients, distance correlation, and a toroidal analogue of Kendall’s $\tau$ in scenarios with complex dynamics including Cauchy-type marginal distributions. At the same time, the test can be implemented with moderate computational cost, which makes it suitable for routine use in circular time series analysis.

Applications to wind direction time series from different meteorological environments further highlight the practical relevance of the proposed methodology. For the daily wind direction series in the Italian Alps, the omnibus test provides little overall evidence against serial independence, suggesting that the series is well approximated by a circular white noise process and that there is limited temporal structure to exploit for modelling or forecasting purposes. In contrast, for the hourly wind direction series in British Columbia, serial independence is strongly rejected across several lags, revealing persistent temporal dependence with important implications for subsequent modelling and forecasting. Dependence at a given lag can be further investigated by examining the corresponding CQA estimates across the considered quantile levels and radii, yielding a detailed and interpretable description of direction-specific serial dependence patterns that classical circular correlation measures cannot reveal. Moreover, the proposed tests naturally give rise to intuitive graphical tools for visualizing and interpreting the serial dependence structure of circular time series. Overall, the CQA-based testing framework broadens the repertoire of tools available for circular time series by providing a flexible, interpretable, and statistically meaningful approach to diagnosing serial dependence that is fully adapted to the directional nature of the data.

\section*{Acknowledgments}

The research by José. A. Vilar is suported by the grants PID2020-113578RB-I00 and PID2023-147127OB-I00 "ERDF/EU", funded by MCIN/AEI/10.13039/501100011033/.

\section*{Code availability statement}

The code for the main omnibus test proposed in this paper is available in the GitHub repository: \href{https://github.com/anloor7/PostDoc/tree/main/r_code/white_noise_testing_cts}{https://github.com/anloor7/tests}.

\section*{Data availability statement}

Data used in Sections~\ref{subsectionapp1} and~\ref{subsectionapp2} were obtained from the \texttt{R} packages \textbf{circular}~\citep{circular} and \textbf{BAMBI}~\citep{bambi}, respectively.

\section*{Disclosure statement}

The authors declare that they have no conflicts of interest relevant to the content of this article.

\section*{Declaration of generative AI use}

The authors declare that generative AI was used solely as an auxiliary tool for language editing and not for the development of research ideas. Specifically, ChatGPT was used to improve the clarity and readability of the manuscript after the research and writing had been completed.

\setstretch{1.30}
	\bibliographystyle{agsm}
	\bibliography{test_cqa}
	
\end{document}